\pdfoutput=1
\def\DECIDEarxiv{}
\documentclass[sigconf, nonacm]{acmart}

\usepackage{textcase}
\makeatletter
\expandafter\def\expandafter\@secfont\expandafter{\@secfont\MakeTextUppercase}
\makeatother

\newif\ifextended
\extendedfalse
\ifdefined\DECIDEextended\extendedtrue\fi %
\newif\ifarxiv %
\arxivfalse
\ifdefined\DECIDEarxiv\arxivtrue\extendedtrue\fi %
\newcommand\codeurl{https://github.com/decidesql/decide-sql} %
\newcommand\artifacturl{https://github.com/decidesql/decide-study} %
\newif\ifcodepublic %
\codepublictrue
\makeatletter
\newcommand\appref[1]{\ifextended\ref{#1}\else\@ifundefined{appref@#1}%
  {\textbf{??}\@latex@warning{Reference `#1' undefined}}{\@nameuse{appref@#1}}\fi}
\makeatother
\ifextended\else\InputIfFileExists{appendix-refs}{}{}\fi
\newcommand\ibm{\affiliation{\institution{IBM}\country{USA}}} %

\usepackage{array}
\usepackage{tabularx}
\usepackage{multirow}
\usepackage{xspace}
\usepackage{listings}
\usepackage{needspace}
\usepackage{placeins}
\usepackage{enumitem}

\setlist[itemize]{leftmargin=1.1em, labelsep=0.45em, topsep=2pt, itemsep=1pt, parsep=0pt, partopsep=0pt}
\makeatletter %
\newcommand\para{\def\@toclevel{4}%
  \@startsection{paragraph}{4}{\parindent}%
  {-2.5\p@ \@plus -1\p@ \@minus -.5\p@}%
  {-3.5\p@}%
  {\ACM@NRadjust{\@parfont\@adddotafter}}}
\makeatother

\newcommand{\db}{DecideSQL\xspace}
\newcommand{\bench}{DecideBench\xspace}

\newcommand{\takeaway}[1]{\par\smallskip\noindent\textbf{Takeaway.} \emph{#1}\par}
\newcommand{\Q}[1]{\textbf{Q#1}}
\newcommand{\gentable}[1]{\csname @@input\endcsname tables/gen/#1.tex }

\newcommand{\DbReplayVehicles}{$7\times 10^{-5}$\xspace}
\newcommand{\DbReplayMovies}{$2\times 10^{-16}$\xspace}

\newcommand{\StatVehiclesItemsS}{5,968\xspace}
\newcommand{\StatVehiclesRootsS}{300\xspace}
\newcommand{\StatVehiclesItemsM}{80,583\xspace}
\newcommand{\StatVehiclesRootsM}{3,000\xspace}
\newcommand{\StatMoviesItemsS}{9,800\xspace}
\newcommand{\StatMoviesRootsS}{500\xspace}
\newcommand{\StatMoviesItemsM}{97,923\xspace}
\newcommand{\StatMoviesRootsM}{5,000\xspace}
\newcommand{\StatProductsItemsS}{9,460\xspace}
\newcommand{\StatProductsRootsS}{1,250\xspace}
\newcommand{\StatProductsItemsM}{55,742\xspace}
\newcommand{\StatProductsRootsM}{7,500\xspace}
\newcommand{\StatRootsRatioMin}{six\xspace}
\newcommand{\StatRootsRatioMax}{ten\xspace}
\newcommand{\StatRootsSMin}{300\xspace}
\newcommand{\StatRootsSMax}{1,250\xspace}
\newcommand{\CalRawEceMin}{0.018\xspace}
\newcommand{\CalRawEceMax}{0.201\xspace}
\newcommand{\CalSuites}{five\xspace}
\newcommand{\CalDecisions}{245,856\xspace}
\newcommand{\CalUnrelatedDiff}{0.003\xspace}

\newcommand{\CalEcePlattTwoHundred}{0.017\xspace}

\newcommand{\PackFlipsFlash}{10\%\xspace}
\newcommand{\PackFlipsElephant}{0.2\%\xspace}

\newcommand{\PackFlipsPplxMax}{6\%\xspace}
\newcommand{\PackFlipsFlashForty}{46\%\xspace}
\newcommand{\PackVehPplx}{0.2\%\xspace}
\newcommand{\PackVehFlash}{1.1\%\xspace}
\newcommand{\CostDMTokMin}{71\xspace}
\newcommand{\CostDMTokMax}{262\xspace}
\newcommand{\CostDMMsPerDecision}{26\xspace}
\newcommand{\CostLLMInMin}{115\xspace}
\newcommand{\CostLLMInMax}{288\xspace}
\newcommand{\CostLLMOutMin}{14\xspace}
\newcommand{\CostLLMOutMax}{150\xspace}
\newcommand{\CostLLMSecMin}{0.9\xspace}
\newcommand{\CostLLMSecMax}{3.0\xspace}
\newcommand{\CostFewInMax}{2,006\xspace}
\newcommand{\CostRatioMin}{19\xspace}
\newcommand{\CostRatioMax}{91\xspace}
\newcommand{\CostGemRatioMin}{3\xspace}
\newcommand{\CostGemRatioMax}{8\xspace}
\newcommand{\CostLabelPrice}{\$0.25\xspace}
\newcommand{\CostLabelPriceLow}{\$0.05\xspace}
\newcommand{\CostLabelPriceHigh}{\$1.00\xspace}

\newcommand{\CostGpuHour}{\$3.19\xspace}
\newcommand{\CostSelfPplxMin}{\$0.024\xspace}
\newcommand{\CostSelfPplxMax}{\$0.038\xspace}
\newcommand{\ThruTokEOneLo}{14,400\xspace}
\newcommand{\ThruTokEOneHi}{15,100\xspace}
\newcommand{\ThruTokPplxLo}{1,900\xspace}
\newcommand{\ThruTokPplxHi}{2,400\xspace}
\newcommand{\ThruTokFlashLo}{8,700\xspace}
\newcommand{\ThruTokFlashHi}{9,400\xspace}
\newcommand{\CostBenchOverMin}{14\%\xspace}
\newcommand{\CostBenchOverMax}{46\%\xspace}
\newcommand{\CostCrossLow}{\$1.26\xspace}
\newcommand{\CostCrossCentral}{\$6\xspace}
\newcommand{\CostCrossHigh}{\$25\xspace}
\newcommand{\CostBestLLMMax}{18\%\xspace}
\newcommand{\CostSmallBudget}{25\xspace}
\newcommand{\CostBestLLMSpend}{16 cents\xspace}
\newcommand{\LLMDecisionsS}{401,816\xspace}
\newcommand{\LLMUnparsed}{13\xspace}

\newcommand{\DBEceCalMax}{0.020\xspace}

\newcommand{\EngAucDMMaxMovies}{0.977\xspace}

\newcommand{\EngAucVerbMaxMovies}{0.970\xspace}
\newcommand{\EngUncLlamaMovies}{4\%\xspace}
\newcommand{\EngUncPplxMovies}{24\%\xspace}
\newcommand{\EngBestDMVehicles}{0.412\xspace}

\newcommand{\EngLLMEngines}{23\xspace}
\newcommand{\EngLLMAsIsBest}{1\xspace}
\newcommand{\EngGainMin}{5.5\%\xspace}
\newcommand{\EngGainMax}{10\%\xspace}

\newcommand{\WinRateMovies}{0.55\xspace}

\newcommand{\TxtGainVehicles}{19.2\%\xspace}
\newcommand{\TxtWinVehicles}{0.72\xspace}
\newcommand{\TxtYesPplx}{64\%\xspace}
\newcommand{\TxtYesLlama}{46\%\xspace}
\newcommand{\TxtYesGpt}{32\%\xspace}
\newcommand{\TxtMovFreshNo}{6.5\%\xspace}
\newcommand{\TxtSilentPplx}{90\%\xspace}
\newcommand{\TxtSilentLlama}{67\%\xspace}
\newcommand{\TxtSilentGpt}{47\%\xspace}
\newcommand{\TxtProdAmbPplx}{79\%\xspace}
\newcommand{\TxtProdAmbLlama}{65\%\xspace}
\newcommand{\TxtProdAmbGpt}{54\%\xspace}
\newcommand{\FrGptRankTextMin}{second\xspace}
\newcommand{\FrGptRankTextMax}{third\xspace}
\newcommand{\FrGoldRankMin}{second\xspace}
\newcommand{\FrGoldRankMax}{third\xspace}
\newcommand{\FrGoldRankVehicles}{sixth\xspace}
\newcommand{\TxtTowAmbLlama}{40\%\xspace}
\newcommand{\TxtTowAmbPplx}{5\%\xspace}
\newcommand{\TxtBenchDMMovies}{2\xspace}
\newcommand{\TxtBenchRowsMovies}{9\xspace}
\newcommand{\TxtBenchDMVehicles}{9\xspace}
\newcommand{\TxtBenchRowsVehicles}{10\xspace}
\newcommand{\TxtBenchDMProducts}{4\xspace}
\newcommand{\TxtBenchRowsProducts}{8\xspace}
\newcommand{\TxtCalProd}{0.009\xspace}
\newcommand{\TxtCalProdLo}{0.001\xspace}
\newcommand{\TxtCalProdHi}{0.016\xspace}
\newcommand{\TxtMovAgree}{80\%\xspace}
\newcommand{\EscQueries}{13\xspace}
\newcommand{\EscVariants}{9\xspace}
\newcommand{\EscCellsAll}{26\xspace}
\newcommand{\EscGoldWorse}{17\xspace}

\newcommand{\EscTextWorse}{19\xspace}

\newcommand{\EscGptVehText}{27\%\xspace}
\newcommand{\EscGptVehTextLfo}{20\%\xspace}
\newcommand{\EscPeopleMin}{80\%\xspace}
\newcommand{\EscPeopleMax}{98\%\xspace}
\newcommand{\EscMixBetter}{11\xspace}
\newcommand{\EscMixWorse}{8\xspace}
\newcommand{\EscMixPeopleMin}{16\%\xspace}
\newcommand{\EscMixPeopleMax}{51\%\xspace}
\newcommand{\EscMajoBetter}{13\xspace}
\newcommand{\EscMajoWorse}{6\xspace}
\newcommand{\EscRefsThree}{35\%\xspace}
\newcommand{\EscRefsThreeLo}{30\%\xspace}
\newcommand{\EscRefsThreeHi}{41\%\xspace}
\newcommand{\EscRefsTextGold}{25\%\xspace}
\newcommand{\EscRefsMajoGold}{27\%\xspace}
\newcommand{\EscRefsTextMajo}{17\%\xspace}
\newcommand{\EscRefsMid}{48\%\xspace}
\newcommand{\EscMidHelpsGold}{11\xspace}
\newcommand{\EscMidHelpsText}{14\xspace}
\newcommand{\EscCalpWorseMax}{2\xspace}
\newcommand{\EscCalpBetterMin}{7\xspace}
\newcommand{\EscCalpBetterMax}{9\xspace}
\newcommand{\EscMidTextGainMax}{26\xspace}
\newcommand{\EscLotusOracleMin}{50\%\xspace}
\newcommand{\EscLotusOracleMax}{74\%\xspace}
\newcommand{\EscLotusGoldMax}{13\%\xspace}
\newcommand{\EscLotusTextMax}{49\%\xspace}
\newcommand{\EscCascadeLLMs}{9\xspace}

\newcommand{\BandMidAboveMovies}{5\xspace}
\newcommand{\BandMidVariantsMovies}{8\xspace}
\newcommand{\BandMidShareMovies}{10\%\xspace}

\newcommand{\SelMBand}{154.4\xspace}
\newcommand{\SelMOurs}{74.8\xspace}

\newcommand{\SelMCutFourHundred}{30\%\xspace}

\newcommand{\SelMTowedOurs}{126.4\xspace}
\newcommand{\SelMTowedKim}{184.7\xspace}

\newcommand{\SelAllInstances}{36\xspace}
\newcommand{\SelMKimWins}{5\xspace}
\newcommand{\SelMQueries}{6\xspace}
\newcommand{\DepTauMin}{0.7\xspace}
\newcommand{\DepTauMax}{1.8\xspace}
\newcommand{\DepPredPlattMovies}{18.7\xspace}
\newcommand{\DepActualPlattMovies}{21.9\xspace}
\newcommand{\DepPredREMovies}{20.9\xspace}
\newcommand{\DepActualREMovies}{21.5\xspace}

\newcommand{\BenchInstances}{253\xspace}
\newcommand{\BenchTemplates}{10\xspace}
\newcommand{\BenchInstMovies}{83\xspace}
\newcommand{\BenchInstVehicles}{116\xspace}
\newcommand{\BenchInstProducts}{54\xspace}
\newcommand{\BenchDMWins}{24\xspace}
\newcommand{\BenchRows}{27\xspace}
\newcommand{\BenchDMSig}{6\xspace}
\newcommand{\BenchLLMSig}{1\xspace}
\newcommand{\BenchDMWinsLo}{19\xspace}
\newcommand{\BenchDMWinsHi}{25\xspace}

\newcommand{\BenchCascadeBest}{18\xspace}
\newcommand{\BenchCascadeBestHeld}{12\xspace}

\newcommand{\RulesLateTunedMax}{0.013\xspace}
\newcommand{\RulesMHavingTuned}{0.425\xspace}
\newcommand{\RulesMHavingLate}{0.315\xspace}
\newcommand{\RulesMHavingAsIs}{0.305\xspace}

\newcommand{\SemMovieQueries}{9\xspace}
\newcommand{\SemLlamaGeq}{8\xspace}
\newcommand{\SemLlamaBetter}{4\xspace}
\newcommand{\SemPairMSeven}{0.74\xspace}
\newcommand{\SemPplxMSeven}{0.78\xspace}
\newcommand{\SemAccPplx}{0.884\xspace}

\newcommand{\SemAccLlama}{0.861\xspace}

\newcommand{\CeilPosUnsupMin}{12\%\xspace}
\newcommand{\CeilPosUnsupMax}{20\%\xspace}
\newcommand{\CeilTowedPrecision}{54\%\xspace}

\newcommand{\CeilMovUnsup}{10\%\xspace}
\newcommand{\CeilRead}{394\xspace}
\newcommand{\CeilEsevenVehDiff}{0.1\xspace}
\newcommand{\CeilEsevenMov}{3.8\%\xspace}
\newcommand{\CeilEsevenSampleMov}{6.1\%\xspace}
\newcommand{\CeilMovFull}{7.0\%\xspace}

\newcommand{\CeilPanelCMov}{34\%\xspace}

\newcommand{\CeilReaderVehicles}{0.390\xspace}
\newcommand{\CeilDMVehicles}{0.395\xspace}
\newcommand{\TMShareS}{3.4\%\xspace}
\newcommand{\TMShareM}{0.25\%\xspace}
\newcommand{\TMEceMax}{0.021\xspace}
\newcommand{\TMTowedPrecMMin}{46\%\xspace}
\newcommand{\TMTowedPrecMMax}{49\%\xspace}

\newcommand{\TMTowedKeptM}{15\%\xspace}
\newcommand{\TMTowedKeptS}{97\%\xspace}
\newcommand{\TMOracleTuned}{0.380\xspace}
\newcommand{\TMAsIs}{0.411\xspace}
\newcommand{\TMRecordedTuned}{0.432\xspace}
\newcommand{\CensusDBExists}{50\%\xspace}
\newcommand{\CensusDBNot}{13\%\xspace}
\newcommand{\CensusDBMulti}{88\%\xspace}
\newcommand{\CensusOtherTextQueries}{880\xspace}

\newcommand{\BaseModels}{seven\xspace}
\newcommand{\BaseDiffMin}{0.03\xspace}
\newcommand{\BaseDiffMax}{0.14\xspace}
\newcommand{\BaseWinMin}{79\%\xspace}
\newcommand{\BaseWinMax}{86\%\xspace}

\newcommand{\BasePplxVehicles}{0.395\xspace}

\newcommand{\BaseSixteenShareVehicles}{27\%\xspace}
\newcommand{\TRTexts}{25,228\xspace}

\newcommand{\TRSubstituted}{82\xspace}
\newcommand{\TRKappaMin}{0.78\xspace}
\newcommand{\TRKappaMax}{0.94\xspace}

\newcommand{\TRAgreeEseven}{91\%\xspace}
\newcommand{\TREsevenN}{394\xspace}
\newcommand{\TRKappaEseven}{0.86\xspace}

\newcommand{\TRCost}{\$49\xspace}
\newcommand{\RefInjuryGold}{12\%\xspace}
\newcommand{\RefInjuryText}{15\%\xspace}
\newcommand{\RefInjuryNeg}{0.1\%\xspace}

\newcommand{\PFinalDiffMin}{0.02\xspace}
\newcommand{\PFinalDiffMax}{0.09\xspace}

\newcommand{\ZeroGainMin}{7\%\xspace}
\newcommand{\ZeroGainMax}{25\%\xspace}
\newcommand{\CurveVehAsIs}{0.45\xspace}
\newcommand{\CurveVehTwentyFive}{0.62\xspace}
\newcommand{\LDGainMin}{7\%\xspace}
\newcommand{\LDGainMax}{8\%\xspace}
\newcommand{\VarFlipMin}{0.1\%\xspace}
\newcommand{\VarFlipMax}{2.5\%\xspace}
\newcommand{\VarFlipTokMax}{0.08\%\xspace}
\newcommand{\VarSample}{3,000\xspace}
\newcommand{\VarErrMax}{0.03\xspace}

\newcommand{\BVDeathPos}{3\xspace}
\newcommand{\BVRateMin}{1.9\%\xspace}
\newcommand{\BVRateMax}{9.6\%\xspace}

\newcommand{\BVInstances}{149\xspace}
\newcommand{\BVCompAucMin}{0.99\xspace}

\newcommand{\BVGapBest}{$-$0.024\xspace}
\newcommand{\BVGapBestLo}{$-$0.054\xspace}
\newcommand{\BVGapBestHi}{0.011\xspace}

\newcommand{\BVGapLlama}{$-$0.044\xspace}
\newcommand{\BVGapLlamaLo}{$-$0.072\xspace}
\newcommand{\BVGapLlamaHi}{$-$0.015\xspace}

\newcommand{\BVInstancesEval}{149\xspace}
\newcommand{\BVCascCalMax}{0.006\xspace}
\newcommand{\BVCascRawMin}{0.03\xspace}
\newcommand{\BVCascRawMax}{0.06\xspace}
\newcommand{\BVCascOwnMin}{0.13\xspace}
\newcommand{\BVCascOwnMax}{0.18\xspace}

\newcommand{\PcDmRelease}{October 19, 2026\xspace}
\newcommand{\PcFrom}{October 20\xspace}
\newcommand{\PcTo}{November 5, 2026\xspace}
\newcommand{\PcComplaints}{3,622\xspace}
\newcommand{\PcVehicles}{1,572\xspace}

\newcommand{\PcGoldRiseMin}{0.08\xspace}
\newcommand{\PcGoldRiseMax}{0.16\xspace}
\newcommand{\PcTowPrec}{0.31\xspace}
\newcommand{\PcAucChange}{0.002\xspace}
\newcommand{\PcAucChangeLo}{$-$0.004\xspace}
\newcommand{\PcAucChangeHi}{0.008\xspace}

\newcommand{\SemCovGenerate}{4\xspace}

\newcommand{\SemHdQueries}{21\xspace}

\newcommand{\SemHdEOneGeq}{12\xspace}

\newcommand{\SemHdPplxWorse}{2\xspace}

\newcommand{\SemHdSelN}{11\xspace}

\newcommand{\SemHdSixGapShare}{82\%\xspace}
\newcommand{\SemHdEcomFpEOne}{76\xspace}
\newcommand{\SemHdSixFpEOne}{13\xspace}
\newcommand{\SemHdEcomFpPplx}{46\xspace}

\newcommand{\SemHdEcomFpGpt}{24\xspace}

\newcommand{\SemHdEcomGold}{173\xspace}
\newcommand{\SemLlamaEcomSeven}{0.87\xspace}
\newcommand{\SemHdBootN}{14\xspace}

\newcommand{\SemHdGptPriceIn}{\$0.15\xspace}
\newcommand{\SemHdGptPriceOut}{\$0.60\xspace}
\newcommand{\SemHdCostRatioLow}{3.2\xspace}
\newcommand{\SemHdCostRatioHigh}{20.1\xspace}
\newcommand{\SemHdPriceEOne}{\$0.035\xspace}
\newcommand{\SemHdPricePplx}{\$0.10\xspace}
\newcommand{\SemHdPriceJev}{\$0.042\xspace}
\newcommand{\SemHdCostSelfEOne}{\$1.43\xspace}
\newcommand{\SemHdCostSelfPplx}{\$10.40\xspace}
\newcommand{\CensusExprSemBench}{21\xspace}
\newcommand{\CensusExprSemBenchN}{25\xspace}

\newcommand{\CensusExprLROOne}{221\xspace}
\newcommand{\CensusExprLROOneN}{290\xspace}

\newcommand{\CensusExprLROSeveral}{54\xspace}
\newcommand{\CensusExprLROSeveralN}{60\xspace}

\newcommand{\CensusExprUDA}{33\xspace}
\newcommand{\CensusExprUDAN}{505\xspace}

\newcommand{\CensusExprAll}{329\xspace}
\newcommand{\CensusExprAllN}{880\xspace}
\newcommand{\CensusExprAllShare}{37\%\xspace}
\newcommand{\CensusExprJudged}{91\xspace}
\newcommand{\CensusExprJudgedAgree}{88\xspace}
\newcommand{\CensusExprValidN}{95\xspace}
\newcommand{\CensusExprValidAgree}{92\xspace}

\newcommand{\LinTThreeShare}{15\%\xspace}
\newcommand{\LinDupErrMax}{0.7\%\xspace}

\begin{document}

\title[Do Semantic Query Engines Need LLMs?]{Do Semantic Query Engines Need LLMs?\texorpdfstring{\\}{} An Experimental Study of Decision Models}

\settopmatter{authorsperrow=3}

\author{Oktie Hassanzadeh}
\ibm
\email{hassanzadeh@us.ibm.com}

\author{Long Vu}
\ibm
\email{lhvu@us.ibm.com}

\author{Dharmashankar Subramanian}
\ibm
\email{dharmash@us.ibm.com}

\begin{abstract}
Semantic query processing engines (SQPEs) evaluate predicates written
in natural language inside SQL by prompting large language models
(LLMs), and many send the decisions a cheaper model is unsure of to a larger LLM.
Yet a predicate often asks a question with a fixed set of answers, such
as whether a review is positive, and a new kind of model targets such
questions: \emph{decision models}, small models that answer yes/no,
choice and score questions with a probability for every answer. We
present an experimental study of whether semantic query engines still
need LLMs. Its key idea is to treat the reference as a variable. Every
decision is scored against two references, the gold that people entered
and what its text says, and every engine is calibrated with labels from
the reference it is scored against. We run the study on SemBench and on
\bench, a new benchmark whose answers combine many decisions through
joins, quantifiers, negation and aggregates, in \db, a DuckDB-based
engine in which decision models, LLMs, cascades and recorded decisions
are interchangeable. Without labels, a 9B decision model matches or
beats a 120B LLM on most of the SemBench queries it can answer, at a
twelfth of the cost. With 200 labels per predicate, the best decision
model answers \bench's queries more accurately than every open-weight
LLM against the gold, and escalating its uncertain decisions to an LLM
whose answers are taken as final mostly makes answers worse. Against the
text, which engine wins depends on what a predicate is taken to mean.
\end{abstract}

\maketitle

\pagestyle{plain}
\begingroup\small\noindent\raggedright\textbf{Artifact Availability:}\\
\ifcodepublic
\db is available at \url{\codeurl}. The \bench instances with their gold
and text reference, the recorded decisions, and the scripts that
regenerate every number, table and figure of this paper are available at
\url{\artifacturl}.\par
\else
\db, the \bench instances with their gold and text reference, the
recorded decisions, and the scripts that regenerate every number, table
and figure of this paper will be released as open source.\par
\fi
\endgroup

\section{Introduction}
\label{sec:intro}

Semantic query processing engines (SQPEs) let SQL queries ask questions
that only a reader of the data can answer: does a complaint describe a
fire, is a review positive, are two listings the same kind of product?
Research systems such as LOTUS~\cite{patel2024lotus} and
Palimpzest~\cite{liu2024palimpzest}, and the AI functions of commercial
warehouses~\cite{bigquery_aisql,liskowski2026cortex,databricks_aifunctions},
answer them by prompting a large language model (LLM), typically once per
row. Model calls then dominate the cost of a query, so many engines
first ask a cheaper model and send only the decisions it is unsure of to
a larger LLM. Either way, an LLM is the final judge of what a text says.

A different building block has recently become available. \emph{Decision
models}~\cite{typesafe2026jev,baselabs2026elephant,perplexity2026decider}
are trained for a single job: given a text and a question, they answer
yes or no, pick one of several choices, or assign a score, and they
return a probability with every answer. They generate no text, answer
several questions about the same text in one request, and fit on one
GPU. To a query processor, a decision model is a cheap predicate that
also says how sure it is. Questions with a fixed set of answers, which we
call \emph{decision questions}, suffice for most text queries of
SemBench~\cite{lao2025sembench} and LROBench~\cite{su2026lrobench}
(Section~\ref{sec:bench}), so many semantic queries need nothing more
than a decision model.

On these benchmarks, decision models already compete with LLMs. In our
engine and without labels, we ran the \SemHdQueries{} SemBench queries
that decision questions can answer, once with the 9B decision model
elephant-1 and once with gpt-oss-120b, an open-weight LLM that itself
matches or beats the best published system on most of them. On
\SemHdEOneGeq{} of the queries, elephant-1 matches or beats the LLM.
Table~\ref{tab:semsum} lists the \SemHdSelN{} of these that come from
SemBench's Movie, E-commerce and Cars scenarios; on them, elephant-1
costs a twelfth as much as the LLM and takes about a ninth of its time.
Most of its gap on the other queries comes from three small queries of
SemBench's MMQA scenario, on which it answers from its own knowledge of
an airline rather than from the destinations the table lists. The 26B decision model
pplx-decider closes most of that gap: it trails the LLM on only
\SemHdPplxWorse{} of the \SemHdQueries{} queries, at less than a quarter
of its cost (Appendix~\appref{app:sembench}).

\begin{table}[t]
\caption{The \SemHdSelN{} SemBench Movie, E-commerce and Cars queries
on which elephant-1 matches (within 0.02) or beats gpt-oss-120b, run in
\db without labels at SemBench's scale factors (2,000, 500, 19,672).
Cost at API list prices; quality in
SemBench's metric (1 is best); better values in bold.}
\label{tab:semsum}
\small
\setlength{\tabcolsep}{3.5pt}
\begin{tabular*}{\columnwidth}{@{\extracolsep{\fill}}l rrr rrr@{}}
\toprule
& \multicolumn{3}{c}{elephant-1 (9B)} & \multicolumn{3}{c}{gpt-oss-120b (LLM)} \\
\cmidrule(lr){2-4}\cmidrule(l){5-7}
Query & Cost (\$) & Quality & Time (s) & Cost (\$) & Quality & Time (s) \\
\midrule
\gentable{semsum}
\bottomrule
\end{tabular*}
\end{table}

If results like these carried over to the queries that engines run,
most semantic predicates would no longer need an LLM, and semantic
queries would become about an order of magnitude cheaper. We test how
far they carry under three conditions that engines face and that current
benchmarks do not exercise.

\emph{Answers that combine many decisions.} SemBench's queries, like
those of other benchmarks, rest each answer on one decision, a fixed
few, or an aggregate. Analytical queries often combine many more. A query
for vehicles with a crash complaint but no fire complaint depends on
every complaint about each vehicle, and one wrong fire decision among
dozens removes a vehicle from the answer. None of the
\CensusOtherTextQueries{} text-only queries of three recent benchmarks
negates a property over such a varying set of related rows
(Section~\ref{sec:bench}).

\emph{Two readings of a predicate.} A benchmark scores every engine
against a single reference, and that reference can disagree with the
text the engine reads. In hundreds of NHTSA vehicle complaints, the
narrative says the vehicle was towed while the complaint form says it
was not, and critics mark reviews fresh whose quoted snippet only
retells the plot. A decider that agrees with such labels may be inferring
their source, such as the critic's verdict, rather than reading the text, and a benchmark labeled by an
LLM rewards agreement with that LLM.

\emph{Labels and escalation.} In practice, engines rarely rely on one
model without labels. They calibrate on a few labels and escalate
uncertain decisions to a larger LLM, on the assumption that the LLM is
the better judge of the decisions the small model finds hard. Published cascades
state their guarantees relative to the LLM itself, so whether escalation
helps against a reference the LLM did not produce is an open question.

To test decision models under these conditions, we built two artifacts.
\bench is a benchmark of semantic queries over vehicle complaints, movie
reviews and product reviews whose answers depend on many decisions
through joins, quantifiers, negation and aggregates. Every decision in it
has two references. The \emph{metadata gold} is a field that a person
entered, such as the complaint form, the critic's verdict or the
reviewer's stars. The \emph{text reference}, built by a blind panel of
LLM annotators from three vendors, records what the text says. \db is a DuckDB engine in which decision
models, LLMs, cascades of the two and recorded decisions are
interchangeable deciders behind one SQL function, so every comparison
changes only the decider. Because decision models return probabilities,
\db can also carry them through a query, as a probabilistic
database~\cite{suciu2011pdb} would, and spend extra evidence, such as
labels or LLM calls, on the decisions that change the answer.

With these artifacts, our study answers four questions:
\begin{itemize}[leftmargin=1.75em]
\item[\Q1] How well calibrated are open decision models on query
  predicates, and how many labels does it take to calibrate them
  (Section~\ref{sec:q1})?
\item[\Q2] How do engines built only on decision models compare with
  engines built only on LLMs, against the metadata gold and against what
  the text says, even when the LLMs receive the same labels
  (Section~\ref{sec:q2})?
\item[\Q3] Does sending uncertain decisions to an LLM help, and does the
  answer depend on the reference an engine is calibrated with and scored
  against (Section~\ref{sec:q3})?
\item[\Q4] When answers depend on many decisions, which matters more: how
  the engine decides, or which decisions get more evidence
  (Section~\ref{sec:q4})?
\end{itemize}

\noindent Two of our findings turn on the reference a predicate is
judged by, which decides which engine wins and whether escalation helps.
\begin{itemize}
\item \textbf{Decision models need 200 labels per predicate, or none.} Their raw
  probabilities range from well to poorly calibrated, but a Platt map fit
  on 200 labels per predicate calibrated every one of them on our suites
  and predicates, with labels from the population the query reads. A few dozen labels
  can hurt rare predicates, and when no engine receives labels, the best
  decision model already answers more accurately against the gold than
  every open-weight LLM.
\item \textbf{Against the gold, the best decision model beats open
  LLMs; against the text, it depends on the predicate.} With 200 labels per predicate, the
  best decision model makes \EngGainMin--\EngGainMax{} fewer answer
  errors against the metadata gold than the best open-weight LLM engine
  in each domain, even when the LLMs receive the same labels. No hosted
  frontier LLM beats it beyond noise, nor does a small model trained on the
  same labels, and the LLMs closest to it in accuracy cost
  \CostRatioMin--\CostRatioMax{} times as much. Against what each text
  says, the decision model keeps its lead on vehicle complaints and is
  within noise on product reviews. On movie reviews, the strongest open
  LLM is slightly ahead, within noise, because the decision model sides
  with the critic's verdict where the snippet does not state it.
\item \textbf{Escalating to an LLM mostly makes answers worse.} When an
  engine sends the decisions that matter most to an LLM and takes its
  answers as final, query answers get worse for most LLMs, against the
  gold and the text alike; only escalating a narrow band around 0.5 never
  made them worse beyond noise. Labels from the reference, an upper bound,
  resolve the same decisions far better.
  Calibrating with one reference and scoring against another, or scoring
  against LLM answers, flatters the LLMs, and the references disagree on
  \EscRefsThree{} of the decisions a cascade escalates. The guarantees of
  published cascades, stated relative to the LLM, often fail against the
  gold.
\item \textbf{Which decisions get evidence matters more than how the
  engine decides.} For queries that return sets, carrying probabilities
  through the query and deciding at the answer is no better than a
  well-tuned per-decision threshold, and no decision rule wins on every
  query shape. Choosing the decisions to label by their influence on the
  answer halves the error of a band around 0.5 at the largest budget we
  tried.
\end{itemize}

\noindent In summary, this paper makes three contributions:
\begin{itemize}
\item An experimental study of semantic query processing with decision
  models on SemBench and \bench, against two references, that covers
  calibration, engines with and without LLMs, escalation, and evidence
  acquisition for answers that combine many decisions
  (Sections~\ref{sec:q1}--\ref{sec:q4}), with lessons for engine builders
  (Section~\ref{sec:lessons}).
\item \bench, with two references for every decision, gold ceilings
  per predicate and template, and recorded decisions for offline replay,
  together with a survey of existing benchmarks by lineage shape and by
  whether decision questions can answer their queries
  (Section~\ref{sec:bench}).
\item \db, the testbed, \ifcodepublic released\else to be released\fi{} with \bench (Section~\ref{sec:db}).
\end{itemize}

\section{Background}
\label{sec:background}

This section defines the terms of the study: deciders and their
decisions, how a query's answer depends on the decisions, the rules an
engine can use to turn probabilities into an answer, and the references
an answer is scored against.

\para{Terms.}
A \emph{question} is the yes/no instruction a decider receives, such as
``answer yes if the vehicle was involved in a fire''. A semantic
\emph{predicate} applies a question to a text column in a query. An
\emph{atom} is a predicate of \bench: a question, the column it reads
and the column that holds its gold (Section~\ref{sec:bench}). An
\emph{event} is an item a query reads, such as a complaint, together with
a question about its text, and a \emph{decision} is a decider's answer
for an event, with its probability.

\para{Deciders and calibration.}
An event $e = (i, q)$ asks question $q$ about the text $x_i$ of item $i$ and has a gold
label $y_e \in \{0,1\}$, taken from a field a person entered. A
\emph{decider} returns a probability $p_e$ that the answer is yes. A
decision model reads $p_e$ off its output distribution. An LLM returns
an answer and, when asked, a stated confidence, which we turn into the
probability of a yes. A decider is \emph{calibrated} if, among events
with $p_e \approx p$, a fraction $p$ are positive. A \emph{calibration
map}, such as Platt scaling~\cite{platt1999probabilistic}, is fit on a
few labeled events of the same predicate and turns $p_e$ into a
calibrated $\hat p_e$.

\para{Answers as functions of decisions.}
Under the possible-worlds semantics of probabilistic
databases~\cite{suciu2011pdb}, every assignment of truth values to the
events is a world $W$, and a query $Q$ returns $Q(W)$ in it. A candidate
answer $t$ belongs to $Q(W)$ if and only if its \emph{lineage}
$\varphi_t$, a Boolean formula over events, is true in $W$. A complaint
that reports a fire has a lineage of one event. A vehicle with at least
one fire complaint has the disjunction of its complaints' fire events,
and a vehicle with a crash complaint but no fire complaint has a
disjunction of crash events conjoined with a negated disjunction of fire
events (Table~\ref{tab:templates} lists the shapes of \bench). The gold
answer is $Q(W^*)$, where $W^*$ sets every event to its gold. Every
lineage in \bench is \emph{read-once}, with no event occurring twice in
one answer's lineage, because conjoined literals ask different questions
or read different rows; two complaints with the same narrative are two
events (Appendix~\appref{app:stats}).

\para{Decision rules.}
An engine turns probabilities into an answer with a decision rule, and
we compare three. \emph{As-is} keeps each decider's own decision
($p_e \geq 0.5$, or the LLM's yes or no), uses no labels, and returns
$Q$ of the resulting world. \emph{Tuned} does the same with calibrated
probabilities and, for a query that returns a set, with one threshold
$\theta^*$ per query in place of 0.5. It picks $\theta^*$ among 0.5 and
41 quantiles of the query's calibrated probabilities to minimize the
answer's expected symmetric difference under those probabilities; counts,
\texttt{HAVING} and top-$k$ queries keep 0.5. \emph{Late} returns $t$ if
and only if its answer marginal $P(\varphi_t) = \Pr_W[t \in Q(W)]$
exceeds one half. With independent events, the marginal of a read-once
lineage is a product of terms $1-\prod_e(1-\hat p_e)$ and
$\prod_e(1-\hat p_e)$, which SQL computes with two aggregates when each
event enters its group once (Section~\ref{sec:db}). For counts and rankings, the late rule uses
expected counts, and for \texttt{HAVING} the probability that the count
reaches its threshold. An \emph{engine} is a decider together with its
labels and decision rule.

\para{Escalation and evidence.}
An engine can resolve some events with a stronger source of evidence, a
person or an LLM. Given a budget of $B$ resolutions, a \emph{selection
rule} picks the events to resolve. A \emph{band} picks the events
closest to $0.5$, as cascades do. Two lineage-aware rules instead weigh
each event, in each answer's lineage, by its influence on that answer. \emph{Per-tuple
prices}~\cite{kim2026plans} rank events by their uncertainty times their
influence under per-event decisions, and our
\emph{query-aware} rule picks the events with the largest expected
reduction in that answer's error. Both select in four rounds and
recompute the influence after each; the band selects once. A person sets
an event to its value in the reference the answer is scored against,
so a person's resolution bounds what any resolution can achieve. An
LLM's answer is either taken as final, or treated as evidence that sets
the event to $P(y_e = 1 \mid \hat p_e, \text{answer})$, a map fit on the
labeled events.

\para{References.}
We score an answer $A$ by its symmetric difference $|A \,\triangle\, G|$
with a reference answer $G$. Unless stated otherwise, the reference is
the metadata gold $Q(W^*)$. Section~\ref{sec:bench} adds a \emph{text
reference}, which sets every event to what its text says. To see what a
benchmark labeled by LLMs would conclude, we also score against an
\emph{LLM reference} $Q(W_L)$, where $W_L$ sets every event to an LLM's
answer, or to the majority answer of the other open LLMs.

\section{\db: The Testbed}
\label{sec:db}

The study needs one engine in which only the decider changes between
configurations and every decision is recorded, so that experiments can
be replayed without model calls. \db is that engine. It extends
DuckDB~\cite{raasveldt2019duckdb} with a semantic predicate as a scalar
SQL function, a decision store, calibration maps, and answer
probabilities as SQL aggregates.

\begin{figure}[t]
\begin{lstlisting}
-- vehicles with a crash complaint but no fire complaint
SELECT v.vid, v.make, v.model, v.year,
       p_any(decide(c.narrative, 'crash'))
     * p_none(decide(c.narrative, 'fire')) AS p
FROM vehicle v JOIN complaint c USING (vid)
GROUP BY ALL
HAVING p > 0.5;
\end{lstlisting}
\caption{A \bench query in \db. \texttt{decide} returns the calibrated
probability of a yes; \texttt{p\_any} and \texttt{p\_none} compute the
answer marginal of a read-once lineage.}
\label{fig:sql}
\end{figure}

\para{Decide functions.}
\texttt{decide(text, question)} returns the calibrated probability that
the answer to \texttt{question} about \texttt{text} is yes, and
\texttt{decide\_raw} returns the decider's own probability
(Figure~\ref{fig:sql}). Both look each batch of rows up in the decision
store and ask the decider only for the distinct misses. Answer
probabilities are SQL aggregates.
As in the independent project of a safe
plan~\cite{dalvi2004efficient}, \texttt{p\_any(p)} computes $1-\prod(1-p)$ and \texttt{p\_none(p)}
computes $\prod(1-p)$, so the marginal of a read-once lineage whose
events enter their groups once is an expression over grouped decisions,
and the late rule is a \texttt{HAVING} clause. A tuned threshold is a
comparison on \texttt{decide}.

\para{Deciders.}
The decider is named when the engine starts. It can be a decision model,
sent one question per request or several packed into one; an LLM behind
an OpenAI-compatible gateway, with the prompts of
Section~\ref{sec:setup}; a cascade, which keeps the decision model's
probability outside a band $[\ell, h]$ and asks the LLM inside it; or a
recorded tape, which replays decisions and fails on a miss. Every
decider returns a probability, so the rest of the query does not change.
A refused or missing decision is NULL, as is an aggregate over a group
with one, whereas the experiments count a refusal as a no.

\para{Decision store and calibration.}
Every decision is stored as a row keyed by the decider, the question and
a hash of the input text, in Parquet shards. A decision already in the
store is not requested again, within a query or across queries, so
rerunning a query costs no model calls, though concurrent processes may
each request the same miss. Calibration fits a Platt map
to the labeled texts of a question and stores it with the decider, and
\texttt{decide} then applies it. Recorded tapes also let the experiments
of Sections~\ref{sec:q2}--\ref{sec:q4} run offline, without model calls,
and \db replays them (Appendix~\appref{app:stats}).

\section{\bench}
\label{sec:bench}

\bench is built to show what happens when answers depend on many model
decisions, and to score each of those decisions against two references.
This section describes its domains, templates and tiers, its two
references and how far each can be trusted, and what it covers that
existing benchmarks do not.

\para{Principles.}
Every decision is backed by a field a person entered, such as a
complainant's form, a critic's verdict or a reviewer's stars. LLM labels
are never gold, and the text reference, which LLM annotators produce, is
kept separate from the gold. Each predicate is an atom
(Section~\ref{sec:background}), with a question, an input column and a
gold column, and a query names atoms, so the gold
answer of any query is the same SQL with each atom replaced by its gold
column. Every composition of atoms is therefore checkable, and queries
can come from templates with sampled parameters rather than from
hand-picked cases. All data are third-party and public.

\para{Domains and atoms.}
Table~\ref{tab:domains} lists the three domains. \emph{Vehicles} uses
NHTSA's public complaints about vehicles of model years 2020--2024. Each
complaint has a free-text narrative and form fields that state whether
there was a fire, a crash, an injury or a tow, and these fields are the
gold of the corresponding atoms. \emph{Movies} uses the Rotten Tomatoes
critic reviews of SemBench's Movie scenario~\cite{lao2025sembench},
where the gold of \emph{positive} is the critic's own fresh or rotten
verdict. \emph{Products} uses Amazon reviews of
electronics~\cite{hou2024bridging}, where the gold of \emph{positive}
and \emph{negative} is the reviewer's own star rating. The atoms mix
factual predicates, on which models are nearly always sure, with
subjective ones, on which many decisions are uncertain.

\begin{table}[t]
\caption{\bench domains and atoms. The gold of every atom is a field a
person entered. Roots: the entities a tier samples; texts: the
complaints or reviews about them that the atoms decide.}
\label{tab:domains}
\small
\setlength{\tabcolsep}{3pt}
\begin{tabular*}{\columnwidth}{@{\extracolsep{\fill}}lll rr rr@{}}
\toprule
& & & \multicolumn{2}{c}{Tier S} & \multicolumn{2}{c}{Tier M} \\
\cmidrule(lr){4-5}\cmidrule(l){6-7}
Domain & Atoms & Gold & Roots & Texts & Roots & Texts \\
\midrule
Vehicles & fire, crash, & NHTSA & \StatVehiclesRootsS & \StatVehiclesItemsS & \StatVehiclesRootsM & \StatVehiclesItemsM \\
 & injury, towed & form fields & & & & \\
Movies & positive & critic's verdict & \StatMoviesRootsS & \StatMoviesItemsS & \StatMoviesRootsM & \StatMoviesItemsM \\
Products & positive, & reviewer's & \StatProductsRootsS & \StatProductsItemsS & \StatProductsRootsM & \StatProductsItemsM \\
 & negative & stars & & & & \\
\bottomrule
\end{tabular*}
\end{table}

\para{Templates.}
Each template fixes a lineage shape and is instantiated with sampled
parameters, stratified so that the number of decisions per answer covers
its range (Table~\ref{tab:templates}). T0, with one decision per answer,
is the shape of most existing benchmarks and serves as the baseline. T1
conjoins two questions about the same text. T2--T5 quantify over the
rows related to an answer. T2 asks for one witness, and T3 for witnesses
of two predicates, which one row may provide (requiring two different
rows would change the gold of \LinTThreeShare{} of the positive
vehicles). T4 adds negation, which makes the lineage non-monotone, and
in T5 several answers share decisions. T6--T8 count, filter on and rank
by decisions, and T10 pairs rows through a self-join. T9, which groups by
a decided key, needs choice decisions and is not instantiated in
version~1; we keep the numbering so that template identifiers stay
stable. Version~1 has \BenchInstances{} instances of \BenchTemplates{}
templates at tier S (Table~\ref{tab:bench}). Each instance is one SQL
query over a table of decisions, so the same query returns the gold
answer, an engine's answer or the answer probability.

\begin{table}[t]
\caption{\bench query templates and the lineage of one answer. $x_i$,
$y_i$: two questions about the $i$-th row related to the answer, such
as a vehicle's complaints or a movie's reviews.}
\label{tab:templates}
\small
\setlength{\tabcolsep}{4pt}
\begin{tabularx}{\columnwidth}{@{}lXl@{}}
\toprule
ID & Example & Lineage \\
\midrule
T0 & complaints of make X that report a fire & $x$ \\
T1 & complaints that report a fire and an injury & $x \wedge y$ \\
T2 & vehicles with a fire complaint & $\bigvee_i x_i$ \\
T3 & vehicles with a fire and a crash complaint & $\bigvee_i x_i \wedge \bigvee_j y_j$ \\
T4 & vehicles with a crash but no fire complaint & $\bigvee_i x_i \wedge \neg \bigvee_j y_j$ \\
T5 & components with a fire complaint for make X & $\bigvee_i x_i$, shared \\
T6 & number of positive reviews per genre & $\sum_i x_i$ \\
T7 & vehicles with at least $k$ crash complaints & $\sum_i x_i \geq k$ \\
T8 & top 10 vehicles by fire complaints & top-$k$ by $\sum_i x_i$ \\
T10 & movie review pairs, one positive, one negative & $x_i \wedge \neg x_j$ \\
\bottomrule
\end{tabularx}
\end{table}

\para{Tiers and recorded decisions.}
Tiers sample root entities (vehicles, movies, products), stratified by
their number of related rows. Tier S has \StatRootsSMin{} to
\StatRootsSMax{} roots per domain and is small enough to run every
decider live; tier M has \StatRootsRatioMin{} to \StatRootsRatioMax{}
times as many (Table~\ref{tab:domains}). For every atom and tier we
record every decision model's probability on every event, and on tier S
every LLM's answer and confidence. Engines and selection rules can then
be compared offline, exactly and at no cost, and a new engine needs only
its own tape.

\para{A second reference: what the text says.}
The gold fields were entered by people who knew the facts, not by
readers of the text, yet a semantic predicate can only read the text.
\bench therefore adds a \emph{text reference}. A blind panel of LLM
annotators from three vendors read all \TRTexts{} tier-S texts and
answered every question asked of each. Two readers, from OpenAI and
Google, labeled each question yes, no, silent or ambiguous under fixed
reading rules (Appendix~\appref{app:reading}), without seeing the gold, the metadata or any
model's answer. A model from Anthropic, equally blind, adjudicated every
disagreement and also read 500 random texts per domain. No and silent
form one class, and a question without a majority label is ambiguous. The
panel cost \TRCost, so the reference can be rebuilt for new data.

\para{How far the text reference can be trusted.}
The two readers agree closely, with a Cohen's kappa of
\TRKappaMin--\TRKappaMax{} per atom (Appendix~\appref{app:textref}). The panel also
matches an earlier blind reading by a single LLM reader on
\TRAgreeEseven{} of the \TREsevenN{} decisions of a stratified sample
(Appendix~\appref{app:reading}). Because the panel is made of LLMs, it may share a reading
with the LLM deciders it scores. \bench therefore ships it next to the
metadata gold, never in its place, with each reader's label and, for
each vendor, the label recomputed without that vendor's model.

\para{How far the gold can be trusted.}
Read against the text reference, the gold departs from the text in every
domain (Table~\ref{tab:ceilings}). On Vehicles,
\CeilPosUnsupMin--\CeilPosUnsupMax{} of each atom's gold positives have
no support in the narrative, such as smoke without a fire, or a crash or
an injury ticked on a plain defect complaint. For \emph{towed}, the
narrative also states what the form leaves out. Hundreds of complaints
say the vehicle was towed while the form says it was not, so even a
perfect reader of the text, one that resolves every ambiguous text as the
gold does, reaches a precision of only \CeilTowedPrecision{} against the
gold. On Movies, \CeilMovUnsup{} of the fresh reviews have a snippet that
does not read as positive, and many snippets are mixed. On Products, the
text supports nearly every gold positive. We keep these atoms, because a
query may ask about the facts the form records, and we read every comparison
against the gold relative to these ceilings, which Table~\ref{tab:bench}
also gives per template.

\begin{table}[t]
\caption{Gold ceilings on tier S from the text reference (intervals in
Appendix~\appref{app:reading}). Text disagrees (\%): share of gold positives the text does
not support, of gold negatives whose text says yes, and of all
decisions. Prec.: the precision, against the gold, of a perfect reader
of the text that resolves ambiguity as the gold does (recall: 100 minus
Pos.). Amb.: ambiguous texts (\%).}
\label{tab:ceilings}
\small
\setlength{\tabcolsep}{3.4pt}
\begin{tabular*}{\columnwidth}{@{\extracolsep{\fill}}lr rrr rr@{}}
\toprule
& & \multicolumn{3}{c}{Text disagrees} & & \\
\cmidrule(lr){3-5}
Atom & Gold pos. & Pos. & Neg. & All & Prec. & Amb. \\
\midrule
\gentable{ceilings}
\bottomrule
\end{tabular*}
\end{table}

\para{What \bench adds.}
To see what existing workloads cover, we classified every query of
SemBench~\cite{lao2025sembench}, LROBench~\cite{su2026lrobench} and
UDA-Bench~\cite{deng2026udabench} by the shape of its lineage
(Appendix~\appref{app:sembench}). Most of their queries rest each answer on one decision, or
on a fixed number of decisions about one row or document, and aggregates
are common. Existential quantifiers over a data-dependent set of related
rows are rare, and none of their \CensusOtherTextQueries{} text-only
queries negates over such a set. In \bench, \CensusDBMulti{} of the
instances depend on more than one decision per answer,
\CensusDBExists{} quantify over related rows, and \CensusDBNot{} negate
over them. We also classified each text query by whether decision
questions alone can answer it (Appendix~\appref{app:sembench}); they suffice for most text
queries of SemBench and LROBench, while most of UDA-Bench's queries
extract open values such as names, amounts and dates. Human gold is not
unique to \bench, since SemBench's Movie scenario uses the same critic
verdicts. \bench is also narrower, since its atoms are yes/no decisions
and it has no extraction or semantic join.

\para{Release and version~1.1.}
NHTSA's complaints are public domain. For the Rotten Tomatoes and
Amazon reviews, which carry their sources' terms, \bench ships item
identifiers and the scripts that rebuild every table from the original
downloads, with the query instances, their gold answers, the recorded
decisions and the text reference keyed by item. Version~1.1 adds five
more Vehicles atoms (Appendix~\appref{app:v11}), on which pplx-decider again has the
lowest answer error, within noise of the best LLM.

\section{Experimental Setup}
\label{sec:setup}

This section describes the deciders, how they are served and asked, the
labels every engine receives, and the metrics. \ifextended Appendices~\appref{app:prompts}--\appref{app:postcutoff}
give further details and results.\else Appendices~\appref{app:prompts}--\appref{app:postcutoff}, in the
extended version of this paper, give further details and results.\fi

\para{Decision models.}
We use three open-weight decision models.
elephant-1~\cite{baselabs2026elephant} has 9B parameters and is
fine-tuned from Qwen3.5-9B under the MIT license.
pplx-decider-v1.2~\cite{perplexity2026decider} (pplx-decider) has 26B
parameters on a Qwen3.8-27B backbone, and
pplx-decider-flash-v1.2~\cite{perplexity2026deciderflash} (pplx-flash)
has 4.5B parameters on Qwen3.5-4B and is distilled from larger decision
models; both are released under Apache-2.0. No model card lists its
training data in full (Appendix~\appref{app:prompts}), so we cannot rule out that Rotten Tomatoes snippets or Amazon
reviews were seen in training. On vehicle complaints received after the
models' release, the decision models' lead over the LLMs does not change
beyond noise (Appendix~\appref{app:postcutoff}). The models run on NVIDIA A100 GPUs at fixed revisions
(Appendix~\appref{app:prompts}).

\para{Requests.}
A request to a decision model carries one text and one or more
questions. elephant-1 answers each question in its own \emph{branch}, a
continuation of the shared text that does not see the other questions,
so its answers do not depend on what else a request asks. The pplx
models read the text and all of a request's questions as one
\emph{sequence}, in which every question attends to the others. Unless
stated otherwise, a request carries every question we ask of a text:
seven on Vehicles (fire, crash, injury, death, police report, medical
attention and towed, four of which are \bench atoms), two on Movies
(\emph{positive} and a five-level rating) and three on Products
(\emph{positive}, \emph{negative} and a five-level star rating). Every
decision-model request returned a probability.

\para{LLMs.}
We use four open-weight LLMs (\emph{open LLMs} for short):
gpt-oss-120b, Llama 4 Maverick (17B active parameters, 128 experts),
Mistral Large 3 (675B) and Llama 3.1 405B. All run at temperature 0
behind an OpenAI-compatible LiteLLM gateway to two hosted inference
services (Appendix~\appref{app:prompts}). Each LLM receives the decision model's
question and the text, one decision per call, in up to three prompt
variants (Appendix~\appref{app:prompts}). In the \emph{verbal} variant, it ends its reply
with its answer and its confidence in that answer, from 50 (a guess) to
100 (certain), which we turn into the probability of a yes. The
\emph{few-shot} variant adds four positive and four negative labeled
examples of the predicate. In the \emph{token} variant, it answers with
one word, and the probability of a yes is the normalized probability of
the YES and NO tokens; only the models served with token probabilities
(Mistral Large 3 and Llama 3.1 405B) support it. We also ran two hosted LLMs,
GPT-4.1 and Gemini 2.5 Flash (thinking off), on every decision of tier S
in the verbal and token variants, read GPT-4.1's P(yes) also at the
answer token of its verbal replies, and count a request the provider
refuses as a no. Escalation (Section~\ref{sec:q3}) replays the verbal and
token variants of all six LLMs, \EscVariants{} in all.

\para{Labels and repetitions.}
Every engine receives a budget of 200 labels per atom, drawn as 40 from
each of five equal-size quantile strata of the engine's own probability,
with inverse inclusion weights; a cascade uses the draw of its decision
model. The labels fit the calibration maps of decision models and LLMs
alike. Under the tuned and late rules, labeled events also take their
labeled values in the answer; the as-is rule uses no labels. Table~\ref{tab:engines} averages 25 draws of the labels,
and most other results five. The LLMs' decisions are recorded once, at
temperature 0; reruns change answer errors by at most \VarErrMax{}
(Appendix~\appref{app:stats}).

\para{Metrics.}
Per decision, we report accuracy, AUROC and expected calibration error
(ECE) with equal-mass bins (ten on \bench, fifteen on the calibration
suites of Section~\ref{sec:q1}). Per answer, the \emph{error} of a query
that returns a set (or applies \texttt{HAVING}) is its symmetric
difference with the reference, pooled over instances and draws and
divided by the pooled size of the reference answers. Pooling gives
instances with large answers more weight, and the error exceeds 1 when an
engine's wrong and missing answers outnumber the reference's answers.
The error of a count query is the mean over its groups of
$|c - c^*| / \max(c^*, 1)$, so a group whose reference count $c^*$ is
zero contributes its absolute error; that of a top-$k$ query is one minus
its precision at $k$, with ties in the reference counted as hits.
Averages over templates weight each template equally, and SemBench
queries use SemBench's own metrics. Unless stated otherwise, intervals
are 95\% percentile intervals of a paired bootstrap that resamples
instances within templates, and label draws, with 2,000 replicates. We
call a difference \emph{within noise} if its interval contains zero, and
\emph{beyond noise} otherwise. Escalation experiments report the raw
symmetric difference, averaged over queries and draws, and its change
from no resolutions, with intervals from a bootstrap over queries and,
within them, decision models and draws (Appendix~\appref{app:escalation}). An engine's \emph{win rate} against another is the share of
instances on which its error is lower, with ties counting half.

\section{Q1: Calibration from Few Labels}
\label{sec:q1}

An engine can carry probabilities through a query, or decide which
decisions deserve more evidence, only if the probabilities mean what they
say. This section asks how well calibrated the decision models are out
of the box, how many labels it takes to calibrate them, and whether
packing several questions into one request changes their answers.

\begin{table}[t]
\caption{Calibration of the decision models over the \CalSuites{}
calibration suites outside \bench (\CalDecisions{} decisions): AUROC and
ECE of the raw probabilities, and ECE after a Platt map fit on 50, 100 or
200 stratified labels (means over suites, questions and draws).}
\label{tab:calibration}
\small
\begin{tabular*}{\columnwidth}{@{\extracolsep{\fill}}l rr rrr@{}}
\toprule
& & & \multicolumn{3}{c}{ECE after labels} \\
\cmidrule(lr){4-6}
Model & AUROC & Raw ECE & 50 & 100 & 200 \\
\midrule
\gentable{calibration}
\bottomrule
\end{tabular*}
\end{table}

\para{Calibration suites.}
To see whether calibration holds beyond one data set, we use
\CalSuites{} labeled suites with human gold: 40 entity categories of
DBpedia abstracts, 37 emotions of GoEmotions comments, the sentiment of
Rotten Tomatoes critic reviews, positive and negative star ratings of
Amazon Electronics reviews, and matches between Amazon and Google
product records. Leaving out the two suites that share sources with
\bench changes no cell of Table~\ref{tab:calibration} by more than
\CalUnrelatedDiff.

\para{Raw calibration varies; 200 labels calibrate all three models.}
Out of the box, the models range from well to poorly calibrated, with a
mean raw ECE per model and suite between \CalRawEceMin{} and
\CalRawEceMax{} (Table~\ref{tab:calibration}). Their AUROC is high
throughout, so they order decisions well and need only a monotone map. A
Platt map fit on 200 stratified labels brings the mean ECE to
\CalEcePlattTwoHundred, and isotonic regression does no better. The same
holds on \bench, where calibration matters for the rest of the study: on
tier S, a Platt map fit on 200 labels brings every decision model's ECE
to at most \DBEceCalMax{} on the decisions it was not fit on.

\para{Too few labels can hurt, and none can suffice.}
Labels cost money, so we also varied their number from none to 400 per
atom (five draws each). When no engine receives labels, pplx-decider's
own decisions already answer more accurately against the gold than those
of every open LLM, by \ZeroGainMin{} to \ZeroGainMax{} depending on the
domain;
against the text reference, they still lead on Vehicles and Products but
trail on Movies (Section~\ref{sec:q2}). A few labels can be worse than
none. On Vehicles, pplx-decider's error rises from \CurveVehAsIs{}
without labels to \CurveVehTwentyFive{} with 25 labels per atom, and
stays higher up to 100, because a rare atom such as \emph{fire} has
almost no positives among so few labels and a Platt map fit on them
distorts the probabilities. Calibration pays off once the labels cover
the rare class, and only if they come from the population the query
reads: on SemBench, maps fit on \bench's Movies labels hurt aggregates
over the reviews of one movie (Appendix~\appref{app:sembench}).

\para{Packing changes some models' answers.}
Packing several questions about a text into one request saves requests,
but it can change the answers of a model that reads the questions
together. elephant-1, which answers each question in its own branch, is
unaffected, while pplx-decider changes up to \PackFlipsPplxMax{} of its
decisions on the calibration suites. With the seven Vehicles questions
per request, it changes at most \PackVehPplx, so the comparisons that
follow are not an artifact of packing (Appendix~\appref{app:prompts}).

\takeaway{Open decision models rank well and become calibrated with
about 200 labels per predicate, drawn from the population the query
reads. A few dozen labels can make rare predicates worse, and when no
engine receives labels, the best decision model already beats every
open LLM against the gold. Packing can change the answers of models that read a request's
questions together, so it should be measured for each model and question
set.}

\section{Q2: Decision Models Against LLMs}
\label{sec:q2}

This section asks whether an engine needs an LLM to decide well. Every
engine answers every decision of \bench's tier S, receives the same
budget of 200 labels per atom, and answers all \BenchInstances{}
template instances. We score the answers against both references.
Against the text reference, the 200 labels take the reference's values,
so that an engine is calibrated and scored against the same reading.
Each engine uses the decision rule with the lowest error averaged over
the domain's templates, chosen for each instance on the domain's other
instances (leave-one-out);
choosing it on all instances changes a few weaker engines' errors and
none of the comparisons below.

\begin{table}[t]
\caption{Every decider on \bench tier S as an engine with its best rule
(25 label draws). AUC: AUROC per decision. Gold, Text: answer error
averaged over templates, against each reference. Indented: prompt
variants (eight examples in the prompt; P(yes) from token probabilities
or the answer token of a verbal reply). Best per column in bold. Last
rows: best decision model against best open LLM.}
\label{tab:engines}
\small
\setlength{\tabcolsep}{1.55pt}
\begin{tabular}{@{}l rrr rrr rrr@{}}
\toprule
& \multicolumn{3}{c}{Movies} & \multicolumn{3}{c}{Vehicles} & \multicolumn{3}{c}{Products} \\
\cmidrule(lr){2-4}\cmidrule(lr){5-7}\cmidrule(lr){8-10}
Decider & AUC & Gold & Text & AUC & Gold & Text & AUC & Gold & Text \\
\midrule
\gentable{engines}
\bottomrule
\end{tabular}
\end{table}

\para{One decision at a time, only the strongest LLM keeps up.}
Per decision, the best decision model ranks better than every LLM that
states its confidence in words, in every domain
(Table~\ref{tab:engines}); on Movies its AUROC is
\EngAucDMMaxMovies, against at most \EngAucVerbMaxMovies{} for these
LLMs. Only Llama 3.1 405B, whose probabilities come from its tokens,
ranks as well. It still answers worse, in part because its token
probabilities are nearly always extreme: only \EngUncLlamaMovies{} of its
Movies decisions fall in $(0.1, 0.9)$, against \EngUncPplxMovies{} for
pplx-decider, which leaves the tuned and late rules little to work with.

\para{Against the gold, the best decision model answers more accurately.}
Answers combine decisions, so errors in uncertain decisions compound. In
every domain, the best decision model makes \EngGainMin--\EngGainMax{}
fewer answer errors against the gold than the best open LLM engine of any
variant, and every paired interval excludes zero. The advantage is not
uniform across instances. On most Vehicles and Products instances,
pplx-decider has a lower error than the best open LLM, but on Movies the
two split the
instances evenly (win rate \WinRateMovies, with an interval that
includes one half). There, Llama 3.1 405B wins every single-decision T0
instance, and pplx-decider wins most instances of the existence,
conjunction and negation templates, whose answers combine many
decisions. Giving the LLMs the same labels does not let them catch up.
Nearly every open LLM engine's best rule uses the labels to recalibrate
its confidences, and eight labeled examples in the prompt help some LLMs
in some domains and hurt others. No open LLM variant reaches
pplx-decider in any domain.

\begin{figure}[t]
\centering
\includegraphics[width=\columnwidth]{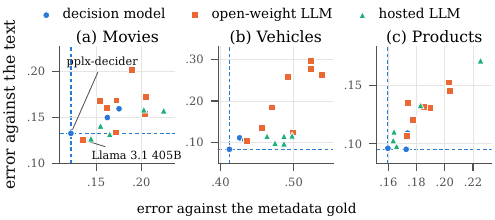}
\caption{Answer error of every engine of Table~\ref{tab:engines}
against the gold and against the text. Dashed lines: the best decision
model on each axis; engines left of (below) them beat every decision
model against the gold (the text).}
\label{fig:references}
\end{figure}

\para{Against the text, the lead depends on the domain.}
Because the metadata gold records facts the text does not always state
(Section~\ref{sec:bench}), we repeat the comparison against the text
reference; Figure~\ref{fig:references} places every engine under both
references. On Vehicles the ordering holds and strengthens: every engine
makes far fewer errors, and the decision model's lead grows to
\TxtGainVehicles{} of the best open LLM's error, with an interval that
excludes zero and a win rate of \TxtWinVehicles. On Products the lead
shrinks to within noise. On Movies, Llama 3.1 405B moves ahead by a
margin within noise, and Movies is the only domain where the gap changes
significantly between the references. These results do not hinge on
how the text reference is built: every domain keeps the sign of its gap
under every variant of the reference we tried, such as dropping
ambiguous texts or one vendor's reader, except Vehicles when ambiguous
texts count as yes (Appendix~\appref{app:textq2}).

\para{The decision model follows labels the text does not state.}
To see why Movies changes, we split the change between snippets the panel
finds ambiguous and snippets that clearly disagree with the critic's
verdict; all of it comes from the clear disagreements (Appendix~\appref{app:textq2}). On
these, pplx-decider follows the verdict more often than any other
decider. Where the critic marked a review fresh but the snippet does not
read as positive, it answers yes in \TxtYesPplx{} of the decisions,
against \TxtYesLlama{} for Llama 3.1 405B and \TxtYesGpt{} for GPT-4.1.
Where the gold and the text agree, it is slightly less accurate than
either. Dropping the ambiguous snippets from the engines and the
reference alike sharpens the effect: the best open LLM's Movies lead
then exceeds noise. On Products, the decision model tracks the star
rating mostly on ambiguous reviews, and without them it leads beyond
noise. On Vehicles, every decider follows the narrative over the form, so
the reference changes the errors but not the order.

\para{Which engine is better depends on what a predicate means.}
A query for positive reviews can ask two different things. If it asks
what the snippet says, the decision model's Movies lead disappears; if it
asks for the critic's verdict, which a snippet often only suggests, the
lead is real. Both are legitimate predicates over the same column. A
benchmark labeled with metadata measures the critic's verdict, and one
labeled by readers measures what the snippet says, so an engine builder
must know which one the users mean before choosing a decider. Only
scoring against both references exposes the difference.

\para{No hosted LLM beats the decision model beyond noise.}
The published systems prompt hosted frontier models, so we also ran
GPT-4.1 and Gemini 2.5 Flash on every decision. Against the gold, the
decision model leads both beyond noise on Movies and Vehicles, and is
within noise of GPT-4.1 on Products. Against the text, GPT-4.1 is the
\FrGptRankTextMin{} or \FrGptRankTextMax{} best engine in every domain,
within noise of the best decision model, and Gemini 2.5 Flash ranks
lower. Under either reference, no frontier LLM is ahead of the
decision model beyond noise (Appendix~\appref{app:prompts}).

\para{Small models with the same labels do worse.}
The advantage could come from any small model calibrated on 200
in-distribution labels. We therefore gave the labels that pplx-decider
receives to \BaseModels{} small models of the kinds that proxy-model
methods use: zero-shot classifiers, logistic regression on sentence
embeddings, and SetFit (Appendix~\appref{app:stats}). In every domain, the best of them has an answer error
\BaseDiffMin--\BaseDiffMax{} higher against the gold, with paired
intervals that exclude zero, and against the text it trails both the
decision models and the best open LLM. Even with eight times as many
labels, the small models close the gap only on Vehicles, where \BaseSixteenShareVehicles{} of the complaints
are then labeled. The advantage comes from the decision models themselves.

\begin{table*}[t]
\caption{\bench tier S per template: answer error against the gold,
pooled over instances and five label draws ($n$: instances), each engine
with its best rule; the best engine per row in bold. DM: pplx-decider. LLM: Llama 3.1
405B with token probabilities. Raw, Cal: among cascades that send the
decision model's uncertain band to an LLM, the one with the lowest mean
error that takes the LLM's answer as final (Raw) or calibrates it (Cal);
Appendix~\appref{app:stats} names them. $^\dagger$: the paired 95\% interval of the
difference from DM excludes zero. Reader: a perfect reader of the text
(Table~\ref{tab:ceilings}), a ceiling rather than an engine. Means
differ slightly from Table~\ref{tab:engines} (25 draws, rules chosen on
held-out instances).}
\label{tab:bench}
\small
\setlength{\tabcolsep}{2.5pt}
\begin{tabular*}{\textwidth}{@{\extracolsep{\fill}}l rrrrr>{\itshape}r rrrrr>{\itshape}r rrrrr>{\itshape}r@{}}
\toprule
& \multicolumn{6}{c}{Movies (\BenchInstMovies)} & \multicolumn{6}{c}{Vehicles (\BenchInstVehicles)} & \multicolumn{6}{c}{Products (\BenchInstProducts)} \\
\cmidrule(lr){2-7}\cmidrule(lr){8-13}\cmidrule(lr){14-19}
Template & $n$ & DM & LLM & Raw & Cal & \upshape Reader & $n$ & DM & LLM & Raw & Cal & \upshape Reader & $n$ & DM & LLM & Raw & Cal & \upshape Reader \\
\midrule
\gentable{bench}
\bottomrule
\end{tabular*}
\end{table*}

\para{The ordering holds across most query shapes.}
Per template (Table~\ref{tab:bench}), pplx-decider is at least as
accurate as Llama 3.1 405B in \BenchDMWins{} of the \BenchRows{} rows
(\BenchDMWinsLo--\BenchDMWinsHi{} over bootstrap resamples); the
exceptions are T0 and T7 on Movies and T1 on Vehicles. Most
per-template differences are within noise: the interval excludes zero in
\BenchDMSig{} rows in favor of the decision model and in \BenchLLMSig{}
(Movies T0) in favor of the LLM. Against the text reference, Llama 3.1
405B is more accurate on most Movies templates, while the Vehicles
ordering holds (Appendix~\appref{app:textq2}). The Reader column shows how much of each
error the gold itself causes. A perfect reader of the text errs about as
much as pplx-decider on Vehicles and more on Movies, and only on Products
would it nearly halve the decision model's error (Appendix~\appref{app:reading}). The high
Vehicles errors thus reflect the gold more than the engines' reading,
and on Movies, part of the decision model's accuracy comes from
agreeing with the gold where the text does not support it.

\para{Decision models are also far cheaper.}
To compare cost on equal terms, we price every model's tokens at the
list price of an API that serves it, checked in November 2026
(Appendix~\appref{app:escalation}); decision-model APIs charge only for input tokens.
pplx-decider, which has no API, is priced as a decision model of its
size, and costs less than a cent per 1,000 decisions. The LLMs closest
to it in accuracy, Llama 3.1 405B and GPT-4.1, cost
\CostRatioMin--\CostRatioMax{} times as much, and the cheapest LLM,
Gemini 2.5 Flash in the token variant, costs
\CostGemRatioMin--\CostGemRatioMax{} times as much and answers worse under
either reference. Labels are the main cost of a decision-model engine:
200 per atom, at an assumed \CostLabelPrice{} each, cost more than five
million of its decisions. When no engine receives labels, pplx-decider
still beats every open LLM against the gold (Section~\ref{sec:q1}).

\para{On SemBench's Movie queries, the strongest open LLM catches up.}
SemBench gives engines no labels, and decision models cannot answer
its other \SemCovGenerate{} text queries, which ask
for generated text such as a director's name. On the \SemHdQueries{}
they can answer, pplx-decider trails gpt-oss-120b on only
\SemHdPplxWorse, but Llama 3.1 405B with token probabilities does at
least as well as pplx-decider on \SemLlamaGeq{} of the
\SemMovieQueries{} Movie queries (Appendix~\appref{app:sembench}). On SemBench, whose
answers rest on one or a few decisions, the strongest open LLM is thus
about as good as the best decision model; on \bench, it is not, with
or without labels
(Section~\ref{sec:q1}).

\takeaway{With 200 labels per predicate and against the metadata gold, an
engine that uses only the best decision model answers more accurately
than one that uses only an open-weight LLM, even when the LLM receives
the same labels, at a fraction of the cost; neither hosted frontier LLMs
nor small models trained on the same labels beat it. Against what the text says, it
keeps its lead on vehicle complaints and is nowhere worse beyond noise,
but its Movies lead against the gold comes from snippets that do not state
the critic's verdict. Scoring against both references separates reading
the text from agreeing with labels it does not support.}

\section{Q3: Escalation to an LLM}
\label{sec:q3}

Cascades send the decisions a small model is unsure of to a larger LLM,
on the assumption that the LLM decides them better. This section tests
that assumption, and asks whether the answer depends on the reference an
engine is calibrated with and scored against. We use \EscQueries{}
existence, conjunction and negation queries with the shapes of T2--T4,
over every root of tier S: on Vehicles, the existence of each atom, a
fire and a crash, and a crash but no fire; on Movies, three queries over
negative top-critic reviews; on Products, four over verified, unverified
and helpful reviews. Every selection rule gets up to 400 resolutions beyond the
200 labels per atom, and we replay the recorded answers of all
\EscVariants{} LLM variants, so that every selection rule and budget sees
the same answers. Each run is scored in two settings in which the
labels, people's resolutions and the reference all come from one source,
the metadata gold or the text reference.

\begin{figure}[t]
\centering
\includegraphics[width=\columnwidth]{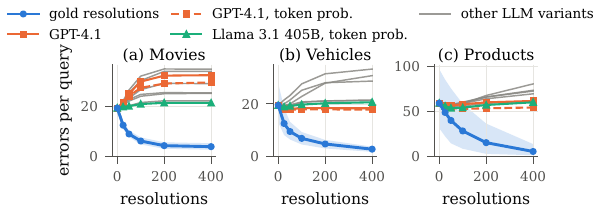}
\caption{Escalation on \bench tier S, with labels, resolutions and
scoring from the gold (query-aware selection, late rule): errors per
query over five label draws, as decisions are resolved with the gold
(95\% interval shaded) or by an LLM whose answer is final (one line per
LLM variant).}
\label{fig:escalation}
\end{figure}

\para{Taken as final, LLM answers make query answers worse.}
We first take each LLM's answer as final, as a cascade does, and send it
the decisions with the largest expected effect on the answer
(query-aware selection). With the labels and the reference both from the
gold, the error rises beyond noise in \EscGoldWorse{} of the
\EscCellsAll{} cells, one per LLM variant and domain
(Figure~\ref{fig:escalation}); with both from the text, it rises in
\EscTextWorse. Under either reference, escalation taken as final is far
more often a loss than a gain.

\para{One LLM helps, and labels help far more.}
Only GPT-4.1 helps beyond noise in either setting. Its largest gain is on
Vehicles against the text, where it cuts the error by \EscGptVehText,
and still by \EscGptVehTextLfo{} against a text reference rebuilt without
the OpenAI reader, so the gain does not come from its vendor's reader;
against the gold, its token variant gains a few percent on Vehicles and
Products. Resolving the same decisions with the reference's own value
cuts the error by \EscPeopleMin--\EscPeopleMax{} under the two
references. This is an upper bound, since a resolution sets an event to
the value it is scored against, but it shows that the decisions
escalation selects are worth resolving.

\para{The labels and the reference must agree.}
An engine calibrated with metadata but judged by readers mixes two
readings of the predicate. When labels and resolutions come from the
gold but answers are scored against the text, escalating to the LLM
looks better in \EscMixBetter{} cells and worse in only \EscMixWorse,
while resolving with the gold makes answers worse by
\EscMixPeopleMin--\EscMixPeopleMax. The apparent gain
comes from the mismatch rather than from the LLM, so an engine must be
calibrated with labels from the reference it will be judged by.

\para{An LLM reference rewards escalation to any LLM\@.}
Scored against the escalated LLM's own answers, every run looks better,
since each resolution sets an event to the value the reference holds. A
benchmark labeled by other LLMs keeps much of this bias: against the
majority answer of the other open LLMs, the same runs look better in
\EscMajoBetter{} cells and worse in only \EscMajoWorse. A reference built
from LLM answers rewards agreement among LLMs, whichever reading of the
predicate is right.

\para{The references disagree on the escalated decisions.}
These results suggest that the references read the escalated decisions
differently, so we measured how often they disagree. On the decisions a
band escalates, the gold, the text and the majority of the open LLMs do
not all agree on \EscRefsThree{} of them (95\% interval
\EscRefsThreeLo--\EscRefsThreeHi), and on \EscRefsMid{} of the decisions
in $[0.3, 0.7)$. Where the LLM and the gold disagree, the text is ambiguous
on roughly half of the decisions and otherwise sides with the LLM more
often than with the gold (Appendix~\appref{app:reading}). A cascade thus escalates many
decisions on which reasonable readings differ, and escalating them
replaces one reading with the LLM's own.

\begin{figure}[t]
\centering
\includegraphics[width=\columnwidth]{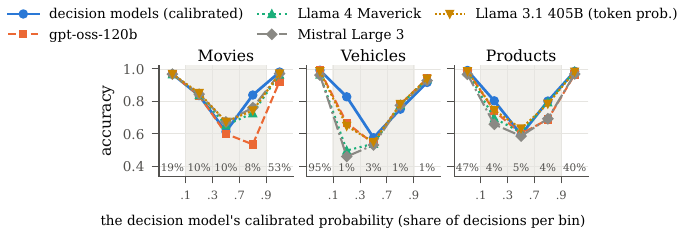}
\caption{Accuracy against the gold by bin of the decision model's
calibrated probability, for the decision models (pooled) and each open
LLM (verbal; token probabilities for Llama 3.1 405B), with each bin's
share of decisions. Shaded: the band $(0.1, 0.9)$ a cascade escalates.}
\label{fig:band}
\end{figure}

\para{Escalating only the band's center does no harm beyond noise.}
Escalation can help only where the LLM is more accurate than the
calibrated decision model, and Figure~\ref{fig:band} shows where that
is. Over the band $(0.1, 0.9)$ that cascades escalate, no LLM is more
accurate than the decision model against the gold, to two decimals. In the band's center,
$[0.3, 0.7)$, most LLM variants are more accurate than the decision
model on Movies and Products. Against the text, with labels from the
text, most are more accurate in every domain, GPT-4.1 by up to
\EscMidTextGainMax{} points on Vehicles (Appendix~\appref{app:escalation}). Accordingly,
sending every decision in $[0.3, 0.7)$ to the LLM and taking its answer
as final never makes answers worse beyond noise, under any of the three
references and with labels from either; it helps in
\EscMidHelpsGold{} of the \EscCellsAll{} cells against the gold and in
\EscMidHelpsText{} against the text. Every wider band, and every
selection that spends the full budget, makes some cell worse against the
gold, so a cascade should escalate only the center of its band.

\para{Calibrated escalation removes most of the harm.}
An LLM's answer can also be treated as evidence. Combining its
probability with the decision model's, by a logistic map fit on the same
labels, makes answers worse beyond noise in at most \EscCalpWorseMax{}
cells under either reference, and better in
\EscCalpBetterMin--\EscCalpBetterMax. Whole cascades in
Table~\ref{tab:bench} behave the same way. Pooled over templates, raw
cascades are less accurate than their decision model against the gold,
while the best calibrated cascade is within noise of pplx-decider, with
an interval of their difference that contains zero in every domain. If the best
cascade is chosen per template on the same gold it is scored against,
from dozens of cascades but only three decision models, a cascade is the
best engine in \BenchCascadeBest{} of the \BenchRows{} rows; chosen on
held-out instances, it is the best in only \BenchCascadeBestHeld.
Against the text, the calibrated cascade is ahead of the decision model
on Products, by \TxtCalProd{} beyond noise (Appendix~\appref{app:textq2}), so a cascade
gains a little where the LLM reads the text better.

\para{Guarantees relative to an LLM do not transfer.}
Published cascades guarantee precision and recall relative to the LLM
that serves as their oracle. Our line-by-line port of the approximate
filter of LOTUS~\cite{patel2024lotus}, run with each LLM variant as the
oracle, meets its targets relative to the oracle in
\EscLotusOracleMin--\EscLotusOracleMax{} of runs, below the rate it
promises, against the gold in at most \EscLotusGoldMax, and against the
text in at most \EscLotusTextMax. A cascade in the style of
BARGAIN~\cite{zeighami2025bargain} meets its targets against the oracle
in nearly every run, but its precision target against the gold in fewer
than half (Appendix~\appref{app:escalation}).

\para{Above a few dollars per query, labels beat any LLM evidence.}
Labels cost more than LLM calls, so we also compare the two at equal cost
against the gold, pricing calls at list prices and labels at an assumed
\CostLabelPrice{} each (Appendix~\appref{app:escalation}). The best LLM evidence, chosen on the
gold at any budget, cuts the error by at most \CostBestLLMMax. In every
domain, \CostSmallBudget{} labels per query, the smallest label budget
we tried and about \CostCrossCentral{} at the assumed price, cut it more.
Labels therefore win from about \CostCrossCentral{} of evidence per
query; below that, a narrow band is the LLM evidence that never hurt beyond noise.

\takeaway{Escalating uncertain decisions to an LLM and taking its answers
as final makes answers worse for most LLMs under either reference. Only
escalating a narrow band around 0.5 never made them worse beyond noise,
and calibrating the LLM's
answers removes most of the harm. Labels from the reference do far more, per
resolution and, beyond a few dollars per query, per dollar. The
references disagree on many of the decisions a cascade escalates, and
mixing label sources or scoring against LLM answers flatters the LLMs,
so an engine that escalates must state its reference and calibrate
against it.}

\section{Q4: Answers with Many Decisions}
\label{sec:q4}

When an answer depends on many decisions, an engine has two levers: how
it turns probabilities into an answer, and which decisions it resolves
with a person. This section asks which lever matters more, with gold
labels as the evidence.

\begin{table}[t]
\caption{Decision rules across templates: answer error against the gold
as in Table~\ref{tab:bench}, decision models pooled, labels drawn from
the tier evaluated. Late uses answer marginals for sets, expected counts
for counts and rankings, and the probability that the count reaches $k$
for \texttt{HAVING}. Errors above 1: more wrong and missing answers than
the gold has answers. Best rule per template and tier in bold.}
\label{tab:rules}
\small
\setlength{\tabcolsep}{2.2pt}
\begin{tabular*}{\columnwidth}{@{\extracolsep{\fill}}l rrr rrr rrr@{}}
\toprule
& \multicolumn{3}{c}{Movies S} & \multicolumn{3}{c}{Vehicles S} & \multicolumn{3}{c}{Vehicles M} \\
\cmidrule(lr){2-4}\cmidrule(lr){5-7}\cmidrule(lr){8-10}
& As-is & Tuned & Late & As-is & Tuned & Late & As-is & Tuned & Late \\
\midrule
\gentable{rules}
\bottomrule
\end{tabular*}
\end{table}

\para{For sets, deciding late is no better than a tuned threshold.}
Carrying probabilities to the answer and deciding there is the natural
use of a probabilistic engine. For queries that return sets (T0--T5,
T10), however, the late rule is no better than the tuned per-decision
threshold (Table~\ref{tab:rules}). The two differ by a few thousandths
on most templates and by at most \RulesLateTunedMax{} averaged over
templates, and the paired interval of that average excludes zero only on
Movies S, where deciding late is slightly worse. A fixed threshold of 0.5
on recalibrated probabilities would be a poor baseline for rare atoms,
because the calibration map flattens them, so the fair comparison is with
the tuned threshold.

\para{The engine's own decisions can win.}
The as-is rule is best on conjunctions of decisions about the same text
(T1), where calibrated probabilities multiplied as if independent
understate the joint probability. On Vehicles M, it also beats the tuned
rule on T1--T3, T7 and T8, because labels are scarce there. The 200
labels cover only \TMShareM{} of an atom's decisions (\TMShareS{} at S),
so few decisions take their gold values. On \emph{towed}, the decision
model's confident yeses match the form less than half the time at tier
M, and most maps fit on 200 labels push nearly all of these yeses below
0.5. With a map fit on every tier-M
decision, the tuned rule beats as-is on average (Appendix~\appref{app:stats}).

\para{No rule wins on aggregates.}
A query that keeps vehicles with at least $k$ crash complaints (T7)
compares a count of decisions with a threshold. The tuned rule, which for
aggregates thresholds calibrated probabilities at 0.5, miscounts rare
atoms: on Vehicles M, its error on T7 is \RulesMHavingTuned, against
\RulesMHavingLate{} for the late rule, which thresholds the probability
that the count reaches $k$, and \RulesMHavingAsIs{} as-is. On counts and
top-$k$ (T6, T8), the best rule
changes with the domain and the tier. A rule chosen for one query shape
should not be reused for another.

\begin{figure}[t]
\centering
\includegraphics[width=\columnwidth]{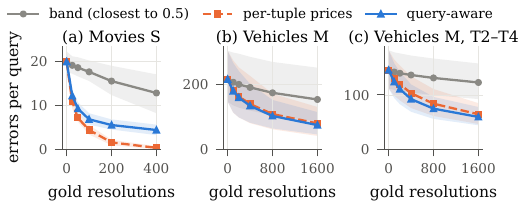}
\caption{Errors per query against the number of decisions resolved
with the gold, by selection rule: (a) the Movies queries of
Section~\ref{sec:q3} at tier S, (b) the Vehicles queries of
Section~\ref{sec:q3} at tier M, (c)
all \SelAllInstances{} Vehicles T2--T4 instances at tier M. Means over
decision models, queries and draws, 95\% intervals shaded; tuned rule
(Figure~\ref{fig:escalation} uses the late rule).}
\label{fig:selection}
\end{figure}

\para{Which decisions to resolve matters.}
A budget of resolutions can be spent on the decisions closest to 0.5, as
a cascade's band does, or on the decisions with the most influence on the
answer. Figure~\ref{fig:selection} compares the two on the six Vehicles
queries of Section~\ref{sec:q3} at tier M, where answers depend on up to
hundreds of complaints. At 1,600 resolutions, both lineage-aware rules
reach about half the band's error: query-aware selection makes
\SelMOurs{} errors per query, against \SelMBand{} for the band. At 400,
the better of the two already cuts the band's error by
\SelMCutFourHundred. Over all T2--T4 instances
of tier M (Figure~\ref{fig:selection}c), query-aware selection again
ends below half the band's error, and with 400 resolutions it does better
than the band does with 1,600.

Between the two lineage-aware rules, per-tuple prices, which keep
verifying uncertain decisions even where an answer looks settled, win on
\SelMKimWins{} of the \SelMQueries{} queries. Query-aware selection still
has the lower mean, because it wins by far where most answers have many
uncertain decisions: on vehicles that were
towed, it reaches \SelMTowedOurs{} errors at 1,600 resolutions, against
\SelMTowedKim{} for per-tuple prices. On Movies S, where the reviews of
one movie share errors, per-tuple prices are best.

\para{Decisions about the same answer are correlated.}
Answer marginals assume that decisions are independent, but the decisions
about one vehicle or one movie share errors. A logistic random-effects
model of the existence queries, with one shared effect per answer added
to the decision model's logit (Appendix~\appref{app:stats}), gives that effect a
standard deviation $\tau$ of \DepTauMin--\DepTauMax. Answer marginals
computed under independence are therefore overconfident: on Movies they
predict \DepPredPlattMovies{} errors per query where the late rule makes
\DepActualPlattMovies. Integrating over the answer effect fixes the
prediction (\DepPredREMovies{} against \DepActualREMovies) but barely
changes the answers, so dependence matters for how far an engine can
trust its answer probabilities, but not for which answers it returns.

\takeaway{For answers with many decisions, which decisions receive gold
labels matters far more than the decision rule: lineage-aware selection
halves the error of a band around 0.5 at the largest budget we tried.
Deciding at the answer is no better than a well-tuned threshold for sets, and no
decision rule wins on every query shape.}

\section{Lessons for Engine Builders}
\label{sec:lessons}

The study suggests five rules for building a semantic query engine.
\begin{itemize}
\item \textbf{Start with a decision model and 200 labels per
  predicate.} The best calibrated decision model was the most accurate decider
  on average against the gold in every domain, though not on every
  template, at a fraction of an LLM's cost. Use enough labels to cover
  a predicate's rare class, or none, as a few dozen can hurt.
\item \textbf{Declare what a predicate is judged by, and calibrate
  against it.} What the text says and the fact behind it rank deciders
  differently, and mixing the two readings, or scoring against LLM
  answers, flattered the LLMs.
\item \textbf{Escalate only a narrow band, and prefer labels.} Taking an
  LLM's answers as final hurt beyond noise unless only decisions
  near 0.5 were sent. Labels
  chosen by their influence on the answer did far more, and beat any LLM
  evidence from a few dollars per query.
\item \textbf{Measure what packing changes.} Packing several questions
  into one request can change the answers of models that read the
  questions together, by an amount that depends on the model and the
  questions.
\item \textbf{Ask an LLM for one word, and do not read a refusal as a
  no.} An LLM that reasons before its answer ranks decisions worse, and
  provider content filters refuse some of the very texts a query is
  looking for (Appendix~\appref{app:prompts}).
\end{itemize}

\section{Related Work}
\label{sec:related}

\para{Semantic query engines and benchmarks.}
Semantic query processing engines evaluate natural-language predicates with a
model, usually a generative LLM prompted once per tuple or pair.
LOTUS~\cite{patel2024lotus} defines semantic operators,
Palimpzest~\cite{liu2024palimpzest} and its optimizer
Abacus~\cite{russo2026abacus} choose models and implementations per
operator, and CAESURA~\cite{urban2024caesura} plans multi-modal queries
with an LLM; cloud warehouses expose such operators as
SQL functions backed by hosted
LLMs~\cite{bigquery_aisql,liskowski2026cortex,databricks_aifunctions}.
Other systems put LLMs behind other interfaces. UQE~\cite{dai2024uqe}
answers SQL-like queries over unstructured data with LLM calls and
sampling, SUQL~\cite{liu2024suql} and BlendSQL~\cite{glenn2024blendsql}
add LLM functions to SQL for hybrid question answering,
Galois~\cite{saeed2024galois} evaluates SQL over the knowledge of an LLM,
and TAG~\cite{biswal2025tag} combines database queries with LLM reasoning
over their results. Over document collections,
DocETL~\cite{shankar2025docetl} rewrites and evaluates processing
pipelines with agents, Aryn~\cite{anderson2025aryn} plans LLM-powered
analytics with its Sycamore engine, and Evaporate~\cite{arora2023evaporate}
extracts structured views with LLMs and code they synthesize.
ELEET~\cite{urban2024eleet} instead extracts values with a small pre-trained
model, and ThalamusDB~\cite{trummer2025thalamusdb} evaluates predicates with
zero-shot models and a few labels requested from the user. Most of these
systems call a generative model for each decision; our study asks when the binary predicates they evaluate need such a
model at all. DeciDB~\cite{mai2026decidb} also extends DuckDB with a
\texttt{DECIDE} clause, but for constrained optimization.
SemBench~\cite{lao2025sembench}, LROBench~\cite{su2026lrobench} and UDA-Bench~\cite{deng2026udabench} compare engines, or implementations of
their operators, on cost and answer quality; our study holds the engine
fixed and varies only the model behind each decision. \bench adds answers
combining many decisions through quantified joins, negation and
aggregates, with human gold and a text reference per decision.

\para{Decision models.}
Decision models answer yes/no, multiple-choice and score questions about a
text with a probability for every option, without generating text.
Jev~\cite{typesafe2026jev} introduced this interface as a closed service, and
open-weight models
followed~\cite{baselabs2026elephant,perplexity2026decider,perplexity2026deciderflash};
entailment-based zero-shot classifiers~\cite{yin2019benchmarking} and
GLiClass~\cite{stepanov2025gliclass} are earlier models of this kind. In
text classification, fine-tuned small models still beat zero-shot
generative LLMs~\cite{bucher2024finetuned}; decision models are not
fine-tuned per predicate, and we calibrate them with a few labels instead.
The models are documented by vendor reports and model cards, and we found none
that evaluates calibration on query predicates against human labels. Two
concurrent papers build on them. JevDB~\cite{wang2026jevdb}
prunes candidate pairs with semijoin reduction and semantic Bloom filters,
decides the rest with Jev, and escalates to an LLM the decisions that fall in
a probability band fitted to the LLM's own judgments.
The per-tuple pricing of Kim~\cite{kim2026plans} weights each decision's
expected error by its contribution to the output to price every tuple, and
relates a plan's expected quality to the dichotomy of tuple-independent
probabilistic databases; it defers evaluation on a real engine. Both take
the probabilities as calibrated and the model that receives escalated
decisions as correct. We test both premises against the gold and the text, and
compare JevDB-style bands and per-tuple prices with query-aware selection as
policies for acquiring evidence.

\para{Cascades, proxies and routing.}
Databases have long screened expensive model predicates with cheap proxies:
NoScope~\cite{kang2017noscope}, BlazeIt~\cite{kang2019blazeit} and
probabilistic predicates~\cite{lu2018probabilistic} filter inputs with
specialized models, TASTI~\cite{kang2022tasti} builds semantic indexes
that answer many such queries from few oracle calls,
ABAE~\cite{kang2021abae} estimates aggregates with expensive predicates by
sampling stratified by a proxy, and SUPG~\cite{kang2020supg} meets a
precision or recall target with high probability. LOTUS's approximate
operators~\cite{patel2024lotus}, BARGAIN~\cite{zeighami2025bargain},
FDJ~\cite{zeighami2025fdj}, SemViews~\cite{hassanzadeh2026semviews} and the
cascades of streaming semantic SQL~\cite{liskowski2026streaming} and Cortex
AISQL~\cite{liskowski2026cortex} carry this idea to LLMs. They save calls
with proxies, decomposed predicates or reused labels, and they define or
guarantee quality relative to the LLM that serves as the oracle; in
BigQuery, proxies over embeddings even preserve the LLM's
accuracy~\cite{chung2026proxy}.
Online cascade learning~\cite{nie2024online} trains a cascade of smaller
models on a stream from the LLM's own answers. FrugalGPT~\cite{chen2023frugalgpt}
and RouteLLM~\cite{ong2025routellm} cascade or route requests between LLMs,
and learning to defer~\cite{mozannar2020defer} routes inputs to a human
expert instead. These methods inherit the oracle's reading
of a predicate, so when the oracle and the gold disagree, a guarantee
relative to the oracle says little about the error against the gold. We
check two such guarantees against the gold and against what the text
says, and find that they often fail.

\para{Probabilistic databases, lineage and human resolution.}
Probabilistic databases give queries over uncertain tuples a possible-worlds
semantics. Over tuple-independent tables, a query is either computable by a
safe plan or \#P-hard~\cite{dalvi2004efficient,dalvi2012dichotomy}, and
MystiQ~\cite{boulos2005mystiq}, Trio~\cite{widom2005trio,benjelloun2008uldb}
and MayBMS~\cite{huang2009maybms} built systems on lineage and compact
representations of possible worlds~\cite{suciu2011pdb}. Lineage is
provenance in the semiring of positive Boolean
formulas~\cite{green2007provenance}, and ProvSQL~\cite{senellart2018provsql}
computes probabilities from provenance circuits. The influence of an input
tuple on an answer has been studied as
sensitivity~\cite{kanagal2011sensitivity},
responsibility~\cite{meliou2010causality} and Shapley
value~\cite{livshits2021shapley,deutch2022shapley}. Choosing what to resolve
under a budget has a long history: Cheng et al.~\cite{cheng2008cleaning}
choose which uncertain objects to clean, and crowd-powered databases spend
a budget of human answers where they matter most, to filter items with
noisy answers~\cite{parameswaran2012crowdscreen}, to sort and join in
Qurk~\cite{marcus2011qurk}, and to pick the questions that most improve
entity resolution~\cite{whang2013question}. Our query-aware selection
follows this line, with calibrated model probabilities as the prior and the
query's lineage as the measure of influence. Recent work takes input
probabilities from LLMs: Saadeh and Senellart~\cite{saadeh2026preserving}
store LLM output distributions in ProvSQL, OrLog~\cite{hoveyda2026orlog}
treats LLM scores as probabilistic facts, and possible worlds have modeled
the run-to-run variation of semantic queries~\cite{hassanzadeh2026variance}.
These probabilities describe a model's outputs and need not be the
chance that a decision is correct, so we recalibrate them from a few labels
before computing answer probabilities over lineage.

\para{Calibration, LLM judges and gold.}
Platt scaling~\cite{platt1999probabilistic} fits a logistic map from scores
to probabilities and suits small label sets better than isotonic
regression~\cite{niculescu2005predicting}, and temperature scaling is its
one-parameter form for neural networks~\cite{guo2017calibration},
including pre-trained transformers~\cite{desai2020calibration}. An LLM's
confidence can be read from token probabilities~\cite{kadavath2022know} or
elicited in words~\cite{lin2022teaching,tian2023just,xiong2024llms}, with
calibration that varies by model, elicitation and task. Contextual
calibration removes the label bias of few-shot prompts without
labels~\cite{zhao2021calibrate}; we instead recalibrate LLM confidences
with the same labels the decision models receive. LLMs used as judges
or annotators often agree with
people~\cite{zheng2023judging,gilardi2023chatgpt}, but agreement varies
widely across tasks~\cite{bavaresco2025llms}, LLM evaluators recognize and
favor their own generations~\cite{panickssery2024llm}, and their criteria
must be aligned with what people mean~\cite{shankar2024validators}; human
labels themselves disagree on ambiguous
items~\cite{pavlick2019inherent,plank2022problem}. Active
testing~\cite{kossen2021active} chooses which test points to label so that
a model's error is estimated from few labels, and prediction-powered
inference~\cite{angelopoulos2023ppi} corrects model-based estimates with a
few gold labels; contribution-weighted PPI~\cite{kim2026plans} weights it
by each tuple's contribution to the output. We instead use a few labels
to recalibrate the decision model toward the reference's reading of each
predicate, and find that an LLM given the same labels still errs more
against the gold.

\section{Conclusion}
\label{sec:conclusion}

This paper asked whether semantic query engines need LLMs. For
predicates with a fixed set of answers, which make up most text queries
of SemBench and LROBench, our answer is mostly no. The best decision
model, calibrated with 200 labels per predicate, was nowhere worse beyond noise
than the best open-weight LLM, under either reference, at a small
fraction of its cost; queries that need generated text, such as
extraction, still need an LLM. On SemBench, without labels, a decision
model matched or beat an open-weight LLM on most of the queries it can
answer. On \bench, whose answers combine many decisions, the best
decision model answered more accurately against the metadata gold than
every open-weight LLM, hosted LLMs did not beat it, and against what the
text says, it led on vehicle complaints and was within noise on
reviews. Beyond the
decisions near 0.5, escalating uncertain decisions to an LLM and taking its
answers as final made answers worse for most LLMs under either
reference, while labels from the reference resolved the same decisions
well.
Because the references disagree on many of the decisions a cascade
escalates, the reference a predicate is judged by and the labels an
engine is calibrated with must be chosen together. Natural next steps
are decision models for joins and extraction, answer-level calibration
under dependent decisions, and predicates with several raters per item.
\ifcodepublic We release\else We plan to release\fi{} \bench, its two references and its recorded decisions with
\db, so that any engine can be measured against both readings of a
predicate.

\FloatBarrier
\bibliographystyle{ACM-Reference-Format}
\bibliography{citation}

\ifextended
\appendix

\section{Questions and Prompts}
\label{app:prompts}

Every decider receives the same question per atom. Decision models
receive it as the question of a yes/no decision; LLMs receive it in the
prompts below.

\para{Questions.}
\begin{itemize}
\item \emph{Vehicles} (fire, crash, injury, towed): ``Answer yes if,
  according to this vehicle complaint, the vehicle was involved in a
  fire / the vehicle was involved in a crash / anyone was injured / the
  vehicle had to be towed, and no otherwise.''
\item \emph{Movies} (positive): ``Answer yes if the critic's review of
  the movie is positive (fresh), and no otherwise.''
\item \emph{Products} (positive, negative): ``Answer yes if, judging from
  this product review, the reviewer rated the product 4 or 5 stars / 1
  or 2 stars, and no otherwise.''
\end{itemize}

\para{Verbal variant.}
System message: ``You decide a yes/no question about a text. End your
reply with exactly two lines: FINAL: YES or FINAL: NO; CONFIDENCE: how
sure you are of that answer, from 50 (a guess) to 100 (certain).'' User
message: ``Question: \emph{question}. Text: \emph{text}.'' A confidence
$c$ for answer yes becomes $p = c/100$, and for answer no $p = 1 -
c/100$; replies without a parsable answer are retried up to six times.
Requests to gpt-oss-120b set no reasoning effort.

\para{Few-shot variant.}
The verbal prompt, preceded by four positive and four negative labeled
examples of the atom as user and assistant turns (``FINAL: YES'' or
``FINAL: NO'', ``CONFIDENCE: 90''), drawn once per atom with a fixed
seed.

\para{Token variant.}
System message: ``You decide a yes/no question about a text. Answer with
exactly one word: YES or NO.'' At most three output tokens, with the ten
most likely tokens and their log-probabilities. $p$ is the total
probability of the tokens that read YES, divided by that of the tokens
that read YES or NO, at the first position where either appears.

{\sloppy \para{Serving and model revisions.}
The decision models run on one server with eight NVIDIA A100 (80 GB)
GPUs: elephant-1 on one GPU under vLLM, pplx-decider in three replicas on
three GPUs, and pplx-flash on one.
The pplx models are pinned to these Hugging Face revisions:
pplx-decider-v1.2 to
{\footnotesize\texttt{cce0f3f800\allowbreak 33e9d89d80\allowbreak 831d5281fd\allowbreak 72124aacce}}
and pplx-decider-flash-v1.2 to
{\footnotesize\texttt{9ff7cf9838\allowbreak e59df461c2\allowbreak 76b699d56b\allowbreak 244d2af58}}.
elephant-1 is served from
{\footnotesize\texttt{baselabs/\allowbreak elephant-1}} under vLLM, which
does not report the revision it loaded; our deployment notes record
revision b3f8a93.
\par}

\para{Training data.}
elephant-1 was trained on 6.21 million decision examples, about a tenth of
them from public decision data, and pplx-decider credits much of its
training data to the tasksource collection of NLP
tasks~\cite{sileo2024tasksource}.

\para{LLM serving.}
The deployment names give the serving precision of three open LLMs, FP8
for both Llama models and FP4 for Mistral Large 3, and gpt-oss-120b is
released with MXFP4 weights for its experts. Requests to gpt-oss-120b
set no reasoning effort, so the service's default applies. A reply
without a parsable answer is retried up to six times; \LLMUnparsed{} of
the \LLMDecisionsS{} LLM decisions on tier S stayed unparsable and count
as a no with probability just below one half.

\para{Hosted LLMs.}
GPT-4.1 (Azure deployment {\footnotesize\texttt{gpt-4.1-2025-04-14}}) and Gemini 2.5
Flash (Vertex AI, thinking disabled) receive the verbal and token
prompts above at temperature 0, with at most 1,000 output tokens for the
verbal variant. Their verbal requests also return token probabilities,
from which we read P(yes) at the answer token after ``FINAL:''. A request
the provider refuses has no answer, and Section~\ref{sec:q2} counts it
as a no. Against the gold, the best hosted LLM ranks
\FrGoldRankMin{} or \FrGoldRankMax{} of all engines on Movies and
Products, but only \FrGoldRankVehicles{} on Vehicles.

\para{Refusals and reasoned answers.}
Two effects of the hosted LLMs bear on how an engine should read LLM
decisions. First, content filters refuse positives: Azure refused
GPT-4.1 on \RefInjuryGold--\RefInjuryText{} of the complaints that
report an injury, by the form or by the text, but on \RefInjuryNeg{} of
the others, so reading a refusal as a no loses recall on exactly the
rows an injury query selects. Second, reasoning before the answer makes
the answer token nearly certain: for GPT-4.1, whose verbal replies open
with a sentence, P(yes) at that token ranks decisions worse than a
one-word reply on every atom, with an AUROC lower by
\PFinalDiffMin--\PFinalDiffMax, while for Gemini 2.5 Flash, which answers
directly, the two rank alike.

\para{Packing.}
Packing several questions about the same text into one request saves
requests, but it can change what a model answers when the model reads the
questions together. To measure this, we asked the DBpedia and GoEmotions
questions both packed and one per request: all 37--40 questions of a
text in one request for pplx-decider, and eight per request for
pplx-flash, whose answers degrade when many more share a request (with
all of them in one request, it changes \PackFlipsFlashForty{} of its
decisions). elephant-1, which
answers each question in its own branch, is unaffected (at most
\PackFlipsElephant{} of decisions move across 0.5). pplx-decider changes
up to \PackFlipsPplxMax{} of its decisions, and pplx-flash up to
\PackFlipsFlash{} with only eight questions per request, with a lower
AUROC when packed. With the seven questions per request of the
Vehicles domain, against one question per request, packing changes at
most \PackVehPplx{} of pplx-decider's decisions and \PackVehFlash{} of
pplx-flash's, so the comparisons below are not an artifact of packing.
The size of the effect thus depends on the model and on the questions,
not only on how many share a request.

\section{Example Template Instances}
\label{app:templates}

One instance per template on Vehicles, written as a logical template.
\texttt{holds(c.cid, 'fire')} is true if complaint \texttt{c} reports a
fire: it stands for the event of item \texttt{c.cid} and the fire question
above, and is not a function of \db, whose \texttt{decide} returns a
probability. An early rule replaces it by a comparison:
\texttt{decide\_raw(c.narrative, 'fire') >= 0.5} under as-is, and
\texttt{decide(c.narrative, 'fire') >= }$\theta$ under the tuned rule,
with $\theta = \theta^*$ for sets and 0.5 otherwise. The late rule
instead evaluates each answer's lineage with the calibrated probabilities
and decides at the answer (Section~\ref{sec:background}): it keeps a set
answer whose marginal exceeds 0.5. The benchmark stores each instance also
as SQL over a table of decisions, which gives the gold answer, any
engine's answer, or the answer probability.

\begin{lstlisting}[basicstyle=\ttfamily\scriptsize]
-- T0: complaints about BMW vehicles that report fire
SELECT c.cid FROM complaint c JOIN vehicle v USING (vid)
WHERE v.make = 'BMW' AND holds(c.cid, 'fire')
-- T1: complaints that report fire and crash
SELECT c.cid FROM complaint c
WHERE holds(c.cid, 'fire') AND holds(c.cid, 'crash')
-- T2: vehicles with a complaint that reports fire
SELECT DISTINCT vid FROM complaint c WHERE holds(c.cid, 'fire')
-- T3: ... and one (possibly the same) that reports crash
SELECT DISTINCT vid FROM complaint c WHERE holds(c.cid, 'fire')
  AND EXISTS (SELECT 1 FROM complaint c2 WHERE c2.vid = c.vid
              AND holds(c2.cid, 'crash'))
-- T4: ... and none that reports crash
  ... AND NOT EXISTS (...)
-- T5: components with a FORD complaint that reports fire
SELECT DISTINCT cc.component FROM complaint c JOIN vehicle v USING (vid)
  JOIN complaint_component cc ON cc.cid = c.cid
WHERE v.make = 'FORD' AND holds(c.cid, 'fire')
-- T6: number of complaints that report fire, per make
SELECT v.make, count(*) FILTER (WHERE holds(c.cid, 'fire'))
FROM complaint c JOIN vehicle v USING (vid) GROUP BY v.make
-- T7: vehicles with at least 2 complaints that report fire
SELECT vid FROM complaint c GROUP BY vid
HAVING count(*) FILTER (WHERE holds(c.cid, 'fire')) >= 2
-- T8: top 5 vehicles by complaints that report fire
SELECT vid, count(*) FILTER (WHERE holds(c.cid, 'fire')) AS v
FROM complaint c GROUP BY vid ORDER BY v DESC LIMIT 5
-- T10: pairs of complaints about one vehicle, both reporting crash
SELECT c1.cid, c2.cid FROM complaint c1 JOIN complaint c2
  ON c2.vid = c1.vid AND c1.cid < c2.cid
WHERE holds(c1.cid, 'crash') AND holds(c2.cid, 'crash')
\end{lstlisting}

\section{Gold Ceilings}
\label{app:reading}

\para{Reading rules.}
The text reference labels each question yes, no, ambiguous or silent
under the following rules, written for an earlier blind reading of a
sample (below) and kept unchanged:
\begin{itemize}
\item \emph{fire}: smoke, a burning smell or melting alone is silent;
  burned parts with no fire stated are ambiguous; flames or ``caught
  fire'' is yes; a fire risk that did not happen is no.
\item \emph{crash}: a collision with a vehicle, a person or an object
  that caused damage is yes, including an earlier crash the narrative
  states; minor contact and crashes implied only by a collision repair
  are ambiguous; a near miss is no.
\item \emph{injury}: any stated hurt, pain, cut or treatment is yes;
  being struck by a part with no harm stated, or illness from fumes, is
  ambiguous; a crash with no word on the occupants is silent.
\item \emph{towed}: towed, a tow truck, or hauled on a trailer is yes; a
  totaled or plainly undrivable vehicle with no tow stated is ambiguous;
  a crash with no word on the vehicle's state is silent.
\item \emph{positive}: the overall stance of the snippet; mixed or
  backhanded is ambiguous; a plot or content summary is silent.
\end{itemize}
The text disagrees with the gold when the gold is yes and the text is
silent or says no, or when the gold is no and the text says yes.
Ambiguous texts count as agreeing, the reading most favorable to the
gold.

\para{Intervals and band decisions.}
Table~\ref{tab:ceilci} gives the ceilings of Table~\ref{tab:ceilings}
with 95\% intervals from 2,000 bootstrap resamples of the decisions. Its
last column takes the decisions a cascade would escalate and on which an
LLM disagrees with the gold: pplx-decider's probability lies in
$(0.2, 0.8)$ and gpt-oss-120b's answer differs from the gold. On roughly
half of them the text is ambiguous, and where it is not, it sides with
the LLM more often than with the gold, in every domain.

\begin{table*}[t]
\caption{Gold ceilings of Table~\ref{tab:ceilings} (\%), with 95\%
bootstrap intervals. Unsup.: share of gold positives the text does not
support; Neg.\ yes: share of gold negatives whose text says yes; Ceil.:
share of all decisions on which the text disagrees with the gold; Prec.:
a perfect reader's precision against the gold; Amb.: share of decisions
whose text is ambiguous. L/G/A: band decisions on which the LLM disagrees
with the gold, by whether the text sides with the LLM, with the gold, or
is ambiguous.}
\label{tab:ceilci}
\small
\begin{tabular}{@{}l rrrrr r@{}}
\toprule
Atom & Unsup. & Neg.\ yes & Ceil. & Prec. & Amb. & L/G/A \\
\midrule
\gentable{ceilci}
\bottomrule
\end{tabular}
\end{table*}

\para{An earlier blind reading.}
Before the panel, a single LLM reader, not a person, labeled a
stratified sample of \CeilRead{} Vehicles and Movies decisions under the
same rules, blind to the gold, the stratum and every model's answer. The
strata, defined by pplx-decider's probability and gpt-oss-120b's answer,
oversample the decisions on which the model or the LLM disagrees with
the gold; their rates were weighted back to tier S by stratum
population, and the decisions in no sampled stratum took the rate of the
nearest one. The panel matches this reading's class on
\TRAgreeEseven{} of the sampled decisions (Cohen's kappa
\TRKappaEseven).

\para{The sample against the full population.}
Table~\ref{tab:ceile7} compares the sample's estimates with the panel's
over every decision and, to separate the reader from the sample, with
the sample's weighting applied to the panel's labels of the same
decisions. On Vehicles the estimates agree: every atom's ceiling is
within \CeilEsevenVehDiff{} percentage points of the panel's.

\para{Movies.}
On Movies the sample estimated a ceiling of \CeilEsevenMov, against
\CeilMovFull{} over every decision, and the panel's labels of the same
sample give \CeilEsevenSampleMov, so the reader and the sample both
contribute. Most of the difference lies in the uncertain decisions on
which the LLM disagrees with the critic's verdict: the earlier reader
found most of the sampled snippets ambiguous, while the panel finds
\CeilPanelCMov{} of the whole stratum disagreeing with the gold. The
panel's estimate lies within the sample's interval, and
Table~\ref{tab:ceilings} reports it.

\begin{table*}[t]
\caption{Ceilings (\%) from the earlier blind reading of a stratified
sample against the text reference. Earlier: the earlier reading's
estimate, with a 95\% interval from a Jeffreys posterior per stratum (on
Vehicles with the reference stratum held at its observed rate; intervals
ignore the finite population, so a stratum read in full puts an estimate
at the edge of its interval). Panel: the same weighting applied to the
panel's labels of the sampled decisions. All: the panel over every
decision (Table~\ref{tab:ceilings}).}
\label{tab:ceile7}
\small
\setlength{\tabcolsep}{3pt}
\begin{tabular}{@{}l rrrr rrrr rrrr@{}}
\toprule
& \multicolumn{4}{c}{Unsup.} & \multicolumn{4}{c}{Neg.\ yes} & \multicolumn{4}{c}{Ceil.} \\
\cmidrule(lr){2-5}\cmidrule(lr){6-9}\cmidrule(lr){10-13}
Atom & Earlier & 95\% & Panel & All & Earlier & 95\% & Panel & All & Earlier & 95\% & Panel & All \\
\midrule
\gentable{ceile7}
\bottomrule
\end{tabular}
\end{table*}

\para{How much of the error is the gold's.}
The Reader column of Table~\ref{tab:bench} gives the error of a perfect
reader of the text, the text reference with every ambiguous text
resolved as the gold, and so shows how much of each error the gold
itself causes. On Vehicles it errs about as much as pplx-decider
(\CeilReaderVehicles{} against \CeilDMVehicles{} averaged over
templates): it is more accurate on most templates, and where it is not,
mostly on \emph{towed}, calibration on the form's labels keeps even the
decision model's most confident tow near one half. On Movies,
pplx-decider, with no labels, beats it on most templates by inferring
the critic's verdict where the snippet does not state it. Only on
Products would a perfect reader nearly halve the decision model's error.
The high Vehicles errors, and part of the Movies accuracy, measure the
gold, not the reading.

\section{The Text Reference}
\label{app:textref}

\para{Panel.}
The two readers are a model from OpenAI and one from Google, and the
adjudicator a model from Anthropic, all at low reasoning effort; the
release records the exact model versions, prompts and settings. Each
request carries one text and every question asked of it: seven on
Vehicles (the four atoms of version~1, the police and medical atoms of
version~1.1, and deaths), one on Movies and two on Products. The rules
of Appendix~\ref{app:reading} cover \emph{fire}, \emph{crash},
\emph{injury}, \emph{towed} and Movies \emph{positive}; rules in the same
style cover the other questions. Every label comes with a reason of at
most twelve words. Azure's content filter refused \TRSubstituted{} texts
to the first reader; a second Anthropic model read them in its place.

\para{Final label.}
No and silent form one class. When the two readers agree, their class is
the label; otherwise the adjudicator's reading decides by majority, and
a question on which all three differ is ambiguous. The adjudicator also
read 500 random texts per domain, on which Table~\ref{tab:textref}
reports the three-way agreement. The released reference has a strict
value (ambiguous counts as no), a lenient one (ambiguous counts as yes)
and, for every vendor, the value without that vendor's models.

\begin{table}[h]
\caption{Text reference on tier S, per atom. $\kappa$: Cohen's kappa of
the two readers on the class (yes, no or silent, ambiguous), with its
bootstrap 95\% interval. Fleiss: Fleiss' kappa of all three models on
the random sample. Yes, Amb.: the reference's share of yes and of
ambiguous labels (\%). Gold: the metadata gold's share of yes (\%).
Rec., Prec.: the reference read as a decider, against the metadata
gold.}
\label{tab:textref}
\small
\setlength{\tabcolsep}{2.2pt}
\begin{tabular}{@{}l c r rrr rr@{}}
\toprule
Atom & $\kappa$ & Fleiss & Yes & Amb. & Gold & Rec. & Prec. \\
\midrule
\gentable{textref}
\bottomrule
\end{tabular}
\end{table}

\section{Statistical Details}
\label{app:stats}

\para{LLM reruns.}
The LLMs' decisions are recorded once, at temperature 0. Two reruns of
each open LLM on \VarSample{} stratified decisions per domain flip
\VarFlipMin--\VarFlipMax{} of the verbal answers and at most
\VarFlipTokMax{} of Llama 3.1 405B's token answers; these flips change
answer errors by at most \VarErrMax.

\para{Duplicate narratives.}
Some Vehicles narratives occur in more than one complaint. Each
complaint is its own event, so the offline analyses of
Sections~\ref{sec:q2}--\ref{sec:q4}, like \db's aggregates, multiply the
copies' probabilities as independent factors. \db's store keeps one
decision per distinct text and question, so the copies of a narrative
share it. Replaying the analyses through \db reproduces their answer
probabilities to within \DbReplayMovies{} on Movies and
\DbReplayVehicles{} on Vehicles, where the copies differ slightly in the
recorded tapes. If instead the copies were
one event, the exact marginals of the answers that contain them change
late-rule errors by at most \LinDupErrMax.

\para{Label draws.}
Five draws understate the variance of the label draw: on Vehicles,
pplx-decider's error is \BasePplxVehicles{} over the five recorded draws
and \EngBestDMVehicles{} over 25, so Table~\ref{tab:engines} pools 25 draws. Each engine
draws its labels from strata of its own probability. Giving every engine
the same randomly drawn labeled events instead keeps the best decision
model \LDGainMin--\LDGainMax{} ahead of the best LLM engine in every
domain, though on Movies the interval of that gap includes zero. The
smaller pplx-flash (4.5B parameters) and elephant-1 (9B) are
within noise of the best open LLM on Vehicles and Products against
the gold, and less accurate on Movies (five recorded draws).

\para{Small models with the same labels.}
The strongest zero-shot classifier was trained on Rotten Tomatoes and
Amazon reviews, so its Movies and Products errors are, if anything,
optimistic. Table~\ref{tab:baselines} gives the small models of
Section~\ref{sec:q2} against the gold, and Table~\ref{tab:baselinesmore} completes it with
two weaker models, and with logistic regression and pplx-decider given
1,600 labels per atom instead of 200. Logistic regression with 1,600
labels per atom stays behind pplx-decider with 200 on Movies and
Products, and passes it on Vehicles only because
\BaseSixteenShareVehicles{} of the complaints are then labeled and take
their gold value; the strongest small models only approach the best
open LLM engine. Against the gold, pplx-decider has a lower error than
the best small model on \BaseWinMin--\BaseWinMax{} of the instances, and
recalibration is part of the best rule of all but \EngLLMAsIsBest{} of the
\EngLLMEngines{} open LLM engines of Table~\ref{tab:engines} across the
three domains.

\begin{table}[h]
\caption{Small models trained on the same labels, on \bench tier S
against human gold. Every model receives the 200 labeled events per
atom that pplx-decider draws, is calibrated by Platt (cross-fitted when
trained on the labels) and uses its best rule; five label draws.
AUROC per decision and answer error as in Table~\ref{tab:engines}. Last
rows: the best small model's error minus pplx-decider's, with the paired
95\% interval.}
\label{tab:baselines}
\small
\setlength{\tabcolsep}{2.6pt}
\begin{tabular}{@{}l rr rr rr@{}}
\toprule
& \multicolumn{2}{c}{Movies} & \multicolumn{2}{c}{Vehicles} & \multicolumn{2}{c}{Products} \\
\cmidrule(lr){2-3}\cmidrule(lr){4-5}\cmidrule(lr){6-7}
Decider & AUROC & Error & AUROC & Error & AUROC & Error \\
\midrule
\gentable{baselines}
\bottomrule
\end{tabular}
\end{table}

\begin{table}[h]
\caption{Further rows of Table~\ref{tab:baselines}, on \bench tier S
against human gold (five label draws).}
\label{tab:baselinesmore}
\small
\setlength{\tabcolsep}{2.4pt}
\begin{tabular}{@{}l rr rr rr@{}}
\toprule
& \multicolumn{2}{c}{Movies} & \multicolumn{2}{c}{Vehicles} & \multicolumn{2}{c}{Products} \\
\cmidrule(lr){2-3}\cmidrule(lr){4-5}\cmidrule(lr){6-7}
Decider & AUROC & Error & AUROC & Error & AUROC & Error \\
\midrule
\gentable{baselinesmore}
\bottomrule
\end{tabular}
\end{table}

\para{Cascades of Table~\ref{tab:bench}.}
Each column of the per-template table holds one engine per domain; the
cascades are the raw and the calibrated cascade with the lowest error
averaged over templates.

\begin{table}[h]
\caption{The cascades of Table~\ref{tab:bench}: decision
model, LLM engine and the band of the decision model's probability sent
to the LLM.}
\label{tab:cascades}
\small
\setlength{\tabcolsep}{2.2pt}
\begin{tabularx}{\columnwidth}{@{}lXX@{}}
\toprule
Domain & Raw & Cal \\
\midrule
\gentable{cascades}
\bottomrule
\end{tabularx}
\end{table}

\para{Dependence model.}
The random-effects model of Section~\ref{sec:q4} is
$y_e \sim \mathrm{Bernoulli}(\sigma(a + b\,\mathrm{logit}\,p_e + \tau
u_t))$, with one standard normal effect $u_t$ per answer $t$. It is fit
by maximum marginal likelihood (Gauss--Hermite quadrature) on 200 labels
drawn as 40 answers of five decisions each.

\para{Decision rules on Vehicles M.}
To find why the tuned rule loses to as-is on more templates at tier M
(Table~\ref{tab:rules}), we recomputed both rules from the recorded
decisions and label draws, under other calibration maps. Per decision,
the 200-label Platt maps calibrate tier M about as well as tier S, with a mean
ECE of at most \TMEceMax{} on every atom at either tier, and the labels,
stratified by the decision model's probability, hold about as many
positives at both tiers. Two differences remain.

\para{The labeled share.}
The labeled decisions take their gold value, and they are \TMShareS{}
of each atom's decisions at tier S but \TMShareM{} at tier M. Without
that substitution, the tuned rule is less accurate than as-is at tier S
on the queries that do not ask about \emph{towed}, as it is at tier M
with or without it: the noise of a map fit on a few positives outweighs
the small miscalibration of the raw probabilities.

\para{Towed.}
At tier M, a complaint the decision model calls towed with $p > 0.9$ is
towed according to the form only \TMTowedPrecMMin--\TMTowedPrecMMax{} of
the time, and slightly more than half the time at tier S. Its calibrated
probability therefore lies near 0.5, and a map fit on 200 labels can
fall on either side: the median map keeps \TMTowedKeptM{} of the towed
gold count above 0.5 at tier M, against \TMTowedKeptS{} at tier S.
Counts, HAVING and top-$k$ threshold calibrated probabilities at 0.5, so
they then undercount towed complaints, and between the tiers the tuned
rule's standing against as-is changes far more on towed instances than
on the others.

\para{The rule transfers.}
A Platt map fit on every tier-M decision makes the tuned rule more
accurate than as-is, \TMOracleTuned{} against \TMAsIs{} averaged over
templates (\TMRecordedTuned{} with 200 labels), and so do the maps fit
on tier S's labels when applied to tier M. What 200 labels drawn at tier
M cannot do is place \emph{towed}'s calibrated probabilities on the
right side of 0.5, or offset their own noise through the decisions they
label.

\section{Engines Against the Text Reference}
\label{app:textq2}

\para{Design.}
Against the text reference, every engine draws its 200 labels per atom
as it does against the gold: which events are labeled depends only on
the engine's own probability, so both references label the same events
in a draw, and the labeled events take the reference's value. The
instances are those of Table~\ref{tab:bench}, whose parameters were
sampled with the gold. A request a hosted LLM's provider refuses counts
as a no. Table~\ref{tab:engines} pools 25 label draws, the reference
variants below 10 or 25 as marked, and the per-template table and the
small models five.

\para{Variants of the reference.}
Table~\ref{tab:textsens} repeats the comparison of the best decision
model with the best open LLM under variants of the reference. The
\emph{lenient} reference counts ambiguous texts as yes. \emph{Tolerant
scoring} does not score an answer whose membership differs between the
strict and the lenient reference, counts a count as wrong only by its
distance to the interval the two give, and counts a top-$k$ pick as
right if it is in the top $k$ under either. \emph{Dropping} ambiguous
texts removes their events from every lineage, for engine and reference
alike, and discards labels on them. \emph{Labels from the gold} fit
each engine to the gold and score it against the text. \emph{Without a
reader} rebuilds the reference without one vendor's model. The last
three rows replace in the gold only the ambiguous decisions, or only the
clear disagreements, by the text reference's value; a two-factor Shapley
split of the gold-to-text change of the gap on these hybrids attributes
the Movies change to the clear disagreements. Every variant keeps each
domain's direction except Vehicles under the lenient reference: on
\emph{towed} narratives the panel finds ambiguous, such as a vehicle that
could not be driven with no tow stated, Llama 3.1 405B answers yes in
\TxtTowAmbLlama{} of the decisions and pplx-decider in \TxtTowAmbPplx.

\para{Vendors.}
Two of the panel's three models come from vendors whose LLMs the text
reference scores. Without the OpenAI reader, GPT-4.1's Movies error
rises most, so the full reference may slightly favor it; the decision
model then leads GPT-4.1 again, within noise.

\begin{table*}[t]
\caption{Best decision model minus best open LLM engine (answer error,
mean over templates; positive: the LLM is better) under variants of the
reference, with the paired 95\% interval and the decision model's
per-instance win rate. $^\dagger$: the interval excludes zero. Labels
and scoring come from the variant unless stated otherwise.}
\label{tab:textsens}
\small
\setlength{\tabcolsep}{3pt}
\begin{tabular}{@{}lr rlr rlr rlr@{}}
\toprule
& & \multicolumn{3}{c}{Movies} & \multicolumn{3}{c}{Vehicles} & \multicolumn{3}{c}{Products} \\
\cmidrule(lr){3-5}\cmidrule(lr){6-8}\cmidrule(lr){9-11}
Reference & Draws & DM$-$LLM & 95\% interval & Win & DM$-$LLM & 95\% interval & Win & DM$-$LLM & 95\% interval & Win \\
\midrule
\gentable{textsens}
\bottomrule
\end{tabular}
\end{table*}

\para{Movies decisions.}
On Movies the gold and the text reference agree on \TxtMovAgree{} of the
decisions; on \TxtMovFreshNo{} the critic marked the review fresh but
the snippet reads no or says nothing about the movie's merit.
Table~\ref{tab:textcells} shows how each decider answers them; within
each class of snippet, pplx-decider also ranks reviews by the verdict
better than any other decider. On fresh
reviews whose snippet is silent, pplx-decider answers yes in
\TxtSilentPplx{} of the decisions, Llama 3.1 405B in \TxtSilentLlama{}
and GPT-4.1 in \TxtSilentGpt. On Products the pattern is weaker and
confined to ambiguous reviews: on reviews rated four or five stars that
the panel finds ambiguous, pplx-decider answers \emph{positive} in
\TxtProdAmbPplx{} of the decisions, Llama 3.1 405B in \TxtProdAmbLlama{}
and GPT-4.1 in \TxtProdAmbGpt.

\begin{table}[h]
\caption{Movies decisions (each decider's own, at 0.5) against both
references. Acc.: accuracy against the gold, against the text on texts
the panel does not find ambiguous, and where the two agree. Yes: share of
yes answers where the critic marked fresh but the snippet reads no or
silent, and where it is silent. Verdict: share of the clear
disagreements on which the decider sides with the gold.}
\label{tab:textcells}
\small
\setlength{\tabcolsep}{2.4pt}
\begin{tabular}{@{}l rrr rr r@{}}
\toprule
& \multicolumn{3}{c}{Acc.} & \multicolumn{2}{c}{Yes, fresh} & \\
\cmidrule(lr){2-4}\cmidrule(lr){5-6}
Decider & Gold & Text & Agree & no & silent & Verdict \\
\midrule
\gentable{textcells}
\bottomrule
\end{tabular}
\end{table}

\para{Per template.}
Table~\ref{tab:benchtext} repeats Table~\ref{tab:bench} against the text
reference. The decision model is at least as accurate as Llama 3.1 405B
on \TxtBenchDMMovies{} of the \TxtBenchRowsMovies{} Movies templates,
\TxtBenchDMVehicles{} of the \TxtBenchRowsVehicles{} Vehicles templates
and \TxtBenchDMProducts{} of the \TxtBenchRowsProducts{} Products
templates. The calibrated cascade, which is within noise of the decision
model against the gold, is ahead of it on Products against the text, by \TxtCalProd{}
(interval \TxtCalProdLo{} to \TxtCalProdHi); it is within noise of the
decision model on Movies and trails it on Vehicles.

The converse of the Reader column of Table~\ref{tab:bench} is the
metadata gold read as an engine and scored against the text reference
(Gold column of Table~\ref{tab:benchtext}). Every engine is more
accurate against the text than the gold itself, on Vehicles by a factor
of several: the engines read the text, and the forms depart from what
it says. A perfect reader that counts ambiguous texts as no, as the text
reference does, errs more against the gold than the Reader column, which
resolves them as the gold does.

\begin{table*}[t]
\caption{Table~\ref{tab:bench} against the text reference, with labels
from the same reference: error per template over five label draws. DM:
the best decision model; LLM: Llama 3.1 405B with token probabilities;
Raw and Cal: the best raw and calibrated cascade. Each column's engine
and rule are chosen for each instance on the domain's other instances.
$^\dagger$: the paired 95\% interval of the difference from DM excludes
zero. Gold: the metadata gold's own answers, scored against the text.}
\label{tab:benchtext}
\small
\setlength{\tabcolsep}{2.5pt}
\begin{tabular}{@{}l rrrrrr rrrrrr rrrrrr@{}}
\toprule
& \multicolumn{6}{c}{Movies} & \multicolumn{6}{c}{Vehicles} & \multicolumn{6}{c}{Products} \\
\cmidrule(lr){2-7}\cmidrule(lr){8-13}\cmidrule(lr){14-19}
Template & $n$ & DM & LLM & Raw & Cal & Gold & $n$ & DM & LLM & Raw & Cal & Gold & $n$ & DM & LLM & Raw & Cal & Gold \\
\midrule
\gentable{benchtext}
\bottomrule
\end{tabular}
\end{table*}

\para{Small models and label counts.}
Against the text reference, the best small model of
Table~\ref{tab:baselines}, retrained on the reference's labels (SetFit
is not), trails both the best decision model and the best open LLM
beyond noise in every domain. With no labels, the best decision model
trails the best open LLM on Movies against the text and leads it on
Vehicles and Products, each beyond noise.

\section{SemBench Queries}
\label{app:sembench}

The queries of Table~\ref{tab:sembench} are the nine Movie queries at
SemBench's base scale (M1--M9) and two Cars queries (C1, C4), scored with
SemBench's own evaluator and metrics against gold recomputed from its
gold SQL. The published systems' numbers are those the SemBench paper
reports. Three queries need a rewrite: M5--M7 ask whether two reviews
share a sentiment, which we evaluate as one decision per review,
combined. For M9, which asks for a score per review, the decision models
answer a five-level score question, and Llama 3.1 405B, which returns
only P(yes), ranks reviews by the probability that they are positive.

The other two decision models beat every published system on M3, M4, M6
and M7; on M8, elephant-1 ties the best and pplx-flash trails it.
Deciding each pair of reviews of M5--M7 directly, as the published
systems do, leaves pplx-decider's scores on M5 and M6 unchanged and
moves M7 from \SemPplxMSeven{} to \SemPairMSeven, still above every
published system. Llama 3.1 405B is better than pplx-decider on
\SemLlamaBetter{} of the Movie queries (M3, M4, M8 and M9): it gets the
small aggregates of M3, M4 and M8 exactly right, although over all
reviews its single decisions are slightly worse (accuracy
\SemAccLlama{} against \SemAccPplx{} for pplx-decider). Calibration maps
fit on \bench's Movies labels \emph{hurt} the aggregates over one movie,
whose reviews are far less often positive than the label pool: labels
for calibration must come from the population the query reads.

\begin{table}[h]
\caption{SemBench text queries (Movie M1--M9, Cars C1 and C4) against
SemBench's human gold, with SemBench's metrics (F1,
$1/(1+\text{relative error})$, Spearman's $\rho$). Our engines decide
each review at 0.5 without labels; Llama: Llama 3.1 405B, token
probabilities. The published systems use Gemini 2.5 Flash (means of
five runs, as reported by SemBench). Best per row in bold.}
\label{tab:sembench}
\small
\setlength{\tabcolsep}{2.4pt}
\begin{tabular}{@{}l rrrr rrrr@{}}
\toprule
& \multicolumn{4}{c}{Ours (\db)} & \multicolumn{4}{c}{Published} \\
\cmidrule(lr){2-5}\cmidrule(lr){6-9}
Query & pplx & flash & eleph. & Llama & LOTUS & PZ & Thal. & BQ \\
\midrule
\gentable{sembench}
\bottomrule
\end{tabular}
\end{table}

\para{Decision models against gpt-oss-120b.}
Table~\ref{tab:semwide} covers all \SemHdQueries{} SemBench text queries
that decision questions can answer, and Table~\ref{tab:semsum} the
\SemHdSelN{} Movie, E-commerce and Cars queries on which elephant-1
matches or beats gpt-oss-120b; it also does on MMQA~3a. The queries run at the scales of the SemBench paper (Movies at 2,000 reviews, E-commerce
at 500 products, MMQA at 200 rows, and Cars at 19,672 cars with their 19,657 complaints). Plans and
questions are the same for every decider; Movie~5--7 decide each review
once and combine the decisions per pair. gpt-oss-120b is asked once per
decision, at temperature~0, with the zero-shot prompt of
Section~\ref{sec:setup} for yes/no questions and prompts in the same
style for choice and score questions, which carry the decision models'
question verbatim. Its stated confidence gives its probability. Its cost
is its recorded tokens, reasoning included, at a list price of
\SemHdGptPriceIn{} and \SemHdGptPriceOut{} per million input and output tokens. The decision models'
cost is their prompt tokens at the list price of a decision-model API,
which charges only for input tokens: \SemHdPriceEOne{} per million for
elephant-1 on Base Labs' own API~\cite{baseten2026pricing}. pplx-decider
and pplx-flash have no API, so we price pplx-decider as Base Labs' 27B
mammoth-1 (\SemHdPricePplx) and pplx-flash as elephant-1; Jev's API
charges \SemHdPriceJev~\cite{typesafe2026models}. On an A100 of our own
kept busy (Appendix~\ref{app:escalation}), elephant-1 would cost \SemHdCostSelfEOne{} over
the queries and pplx-decider \SemHdCostSelfPplx.

The queries on which elephant-1 trails show two kinds of error. MMQA~6a--c
account for \SemHdSixGapShare{} of its gap in mean score. On these queries, which ask whether an airline in a table flies to Frankfurt,
to Germany or to Europe, the table lists each airline's destinations
from one airport. elephant-1 answers about the airline instead of the
list: it says yes for Emirates and flydubai, whose only listed
destination is Dubai, and makes \SemHdSixFpEOne{} false yes decisions
over the three queries; pplx-decider and gpt-oss-120b make none. On
E-commerce~7, which asks whether two products share a category, the gold
uses SemBench's fine-grained article type (a T-shirt is not a shirt).
All three deciders find the \SemHdEcomGold{} pairs of the gold, but
elephant-1 also says yes to \SemHdEcomFpEOne{} other pairs, most of the
same brand, against \SemHdEcomFpPplx{} for pplx-decider and
\SemHdEcomFpGpt{} for gpt-oss-120b. Llama 3.1 405B with token
probabilities, which we also ran on this query, scores
\SemLlamaEcomSeven, between elephant-1 and pplx-decider.
The other gaps rest on a few rows:
Movie~2 keeps the five most confident reviews, and MMQA~3f has few
positives.

Most per-query differences are within sampling noise. A paired bootstrap
over each query's rows (reviews, products, movies or cars) is possible
on \SemHdBootN{} queries; on them elephant-1 is worse than gpt-oss-120b
beyond noise only on E-commerce~7, and better on the two Cars queries
with the most rows, 1 and 10. At list prices, both
decision models cost less than gpt-oss-120b on every query, and
elephant-1 stays cheaper at every list price we found for gpt-oss-120b:
at the cheapest, gpt-oss-120b costs \SemHdCostRatioLow{} times as much,
and at the dearest, \SemHdCostRatioHigh{} times. On our own A100,
pplx-decider would cost about as much as gpt-oss-120b's list price: it is
a dense 26B model, while gpt-oss-120b is a mixture of experts that
activates about 5B of its parameters per token~\cite{openai2025gptoss}. In time, every decision model finishes the
queries in a fraction of gpt-oss-120b's time, most of which goes to
reasoning tokens.

\begin{table*}[tp]
\caption{Every SemBench query that decision questions can answer, without labels:
quality (SemBench's metric) and cost (\$) per query of every decision
model and of gpt-oss-120b, best quality per query in bold. Ask: the
decision each row needs (y/n; a choice among categories; a score; a
pair of records). Metrics: F1@$k$, F1 with \texttt{LIMIT}~$k$; RE,
$1/(1+\text{relative error})$; $\rho$, Spearman; ARI, adjusted Rand
index; mF1, macro F1. Pub.: best published system (Gemini 2.5 Flash).
Cost: tokens at list price (decision models: input tokens only); time:
wall clock, up to eight calls in flight.}
\label{tab:semwide}
\small
\setlength{\tabcolsep}{4pt}
\begin{tabular}{@{}lll rr rr rr rr r@{}}
\toprule
& & & \multicolumn{2}{c}{elephant-1 (9B)} & \multicolumn{2}{c}{pplx-decider (26B)} &
\multicolumn{2}{c}{pplx-flash (4.5B)} & \multicolumn{2}{c}{gpt-oss-120b} & \\
\cmidrule(lr){4-5}\cmidrule(lr){6-7}\cmidrule(lr){8-9}\cmidrule(lr){10-11}
Query & Ask & Metric & qual. & \$ & qual. & \$ & qual. & \$ & qual. & \$ & Pub. \\
\midrule
\gentable{semwide}
\bottomrule
\end{tabular}
\end{table*}

\begin{table}[h]
\caption{Lineage shapes of semantic-query benchmarks. Qs: queries;
Text: queries whose semantic operators read only text; Dec.: share of
the text queries that yes/no, choice and score decisions alone can
answer. Then the share of
queries whose answers depend on one decision, a fixed number $k$, any of
$n$ related rows, none of $n$, or an aggregate over $n$ (classes
overlap); share with negation over related rows; share with gold for
every decision.}
\label{tab:census}
\small
\setlength{\tabcolsep}{1.2pt}
\begin{tabular}{@{}lrrrrrrrrrr@{}}
\toprule
Workload & Qs & Text & Dec. & 1 & $k$ & $\exists n$ & $\nexists n$ & agg & NOT & gold \\
\midrule
\gentable{census}
\bottomrule
\end{tabular}
\end{table}

\para{Census of decision questions.}
To count the queries of existing benchmarks that decision questions
alone can answer, we classified the \CensusExprAllN{} text-only queries
of Table~\ref{tab:census}. Rules over each operator's output and schema
classify most of them: a filter, a join predicate, a classification into
the values the schema lists, a ranking or a comparison can be asked as
decisions, while extracting a name, a number or a date, an open label or
generated text cannot. The \CensusExprJudged{} LROBench imputations need
judgment; Claude Opus 5.5 and GPT-6.1 classified them independently,
agreed on \CensusExprJudgedAgree, and we settled the rest by reading
them. On a stratified sample of \CensusExprValidN{} rule-classified
queries, both models agree with the rules on \CensusExprValidAgree. In
all, decision questions can answer \CensusExprAll{} of the
\CensusExprAllN{} queries (\CensusExprAllShare): \CensusExprSemBench{} of SemBench's
\CensusExprSemBenchN{} text queries, \CensusExprLROOne{} of LROBench's
\CensusExprLROOneN{} single-operator and \CensusExprLROSeveral{} of its
\CensusExprLROSeveralN{} multi-operator queries, and \CensusExprUDA{} of
UDA-Bench's \CensusExprUDAN, whose queries mostly extract attributes from
documents.

\section{Escalation and Cost Details}
\label{app:escalation}

\para{Design.}
The escalation replays the verbal variants of gpt-oss-120b, Llama 4
Maverick, Mistral Large 3, GPT-4.1 and Gemini 2.5 Flash, and the token
variants of Mistral Large 3, Llama 3.1 405B, GPT-4.1 and Gemini 2.5 Flash;
Mistral's token probabilities were recorded on Vehicles and Movies only,
which leaves \EscCellsAll{} combinations of LLM variant and domain. In
the gold setting the 200 labels per atom and every resolution by a person
take the metadata gold; in the text setting both take the strict text
reference. Query-aware selection picks, in four rounds, the decisions with
the largest expected reduction of $\min(P, 1-P)$ under the late rule.
The reduction is computed for each occurrence of a decision in an answer's
lineage, for that answer alone, and each round resolves the occurrences
with the largest reductions, then recomputes them. The majority reference for an LLM target is the
majority answer of the open LLMs from other families; for people it is the
majority of all four open LLMs, with ties counted as no. Intervals come
from a two-level bootstrap with 1,000 resamples: queries within a domain,
then the (decision model, label draw) cells of each query; a relative
change is paired with the error at zero resolutions.

\begin{table*}[t]
\caption{Escalation to every LLM variant on the queries of
Section~\ref{sec:q3}: relative change of the answer error (\%) at 400
resolutions, query-aware selection, the LLM's answer taken as final.
Gold: labels and scoring from the metadata gold. Text: labels and scoring
from the text reference. Mixed: labels from the gold, scored against the
text. Others: labels from the gold, scored against the majority answer of
the other open LLMs (for people, of all four). Last row: the same
decisions resolved with the value of the reference that supplies the
labels. $^\dagger$: the 95\% interval excludes zero.}
\label{tab:escllm}
\small
\setlength{\tabcolsep}{3pt}
\begin{tabular}{@{}l rrrr rrrr rrrr@{}}
\toprule
& \multicolumn{4}{c}{Movies} & \multicolumn{4}{c}{Vehicles} & \multicolumn{4}{c}{Products} \\
\cmidrule(lr){2-5}\cmidrule(lr){6-9}\cmidrule(lr){10-13}
LLM & Gold & Text & Mixed & Others & Gold & Text & Mixed & Others & Gold & Text & Mixed & Others \\
\midrule
\gentable{escllm}
\bottomrule
\end{tabular}
\end{table*}

\para{Per LLM.}
Table~\ref{tab:escllm} gives every cell behind Section~\ref{sec:q3}.
Against its own reference, taking an LLM's answer as final makes every
run look better, which follows from the reference's definition and is not
shown. On the 400 decisions a band escalates, the text and the gold
differ on \EscRefsTextGold{} of the decisions, the other LLMs' majority and
the gold on \EscRefsMajoGold, and the text and that majority on
\EscRefsTextMajo: the LLMs read the text more like the panel than like the
gold, yet they differ from both.

\para{The center of the band.}
Figure~\ref{fig:band} in Section~\ref{sec:q3} bins decisions by the
decision model's calibrated probability. Pooled over the band $(0.1, 0.9)$, no LLM is more accurate than
the calibrated decision model against the gold, to two decimals, and on
Vehicles every LLM is less accurate. In the bin $[0.3, 0.7)$, \BandMidAboveMovies{} of the
\BandMidVariantsMovies{} LLM variants on Movies are more accurate, but the
bin holds only \BandMidShareMovies{} of the Movies decisions. Against the
text, with the decision model calibrated on the text's labels, most LLM
variants are more accurate in $[0.3, 0.7)$ in every domain, the hosted LLMs
most of all, which is why escalating that bin helps more often against
the text than against the gold.

\para{Cascades with guarantees.}
We ported the approximate filter of LOTUS line by line, from both its
library and its paper: importance-sampling weights, a sample capped at a
prefix of rows, correction factors, quantile calibration, and the two
thresholds with their split of $\delta$, with the LLM variant as the
oracle on every row. On random inputs its thresholds equal the library's
exactly. Two differences remain: rows are permuted in every trial, and a
refused request counts as a no, whereas LOTUS reads an unparsed reply as
a yes. The BARGAIN-style cascade is a simplified re-implementation:
fixed-sequence Clopper--Pearson tests on a uniform sample. Each method runs
100 trials per domain, atom, decision model and oracle
(Table~\ref{tab:cascadesim}). No guarantee relative to a reader of the
text can hold against a gold the text does not support: on \emph{towed},
even a perfect reader's precision against the gold is
\CeilTowedPrecision{} (Table~\ref{tab:ceilings}).

\begin{table}[h]
\caption{Cascades with oracle-relative guarantees: share of runs (\%)
whose precision and recall (LOTUS), accuracy or precision (BARGAIN-style)
reach the target $T$, measured against the LLM oracle (O), the metadata
gold (G) and the text reference (X), at failure probability $\delta$;
means over \EscCascadeLLMs{} LLM variants as oracles, domains and atoms.
The guarantee promises at least $1-\delta$ against the oracle.}
\label{tab:cascadesim}
\small
\setlength{\tabcolsep}{2.4pt}
\begin{tabular}{@{}ll rrr rrr@{}}
\toprule
& & \multicolumn{3}{c}{$\delta = 0.2$} & \multicolumn{3}{c}{$\delta = 0.05$} \\
\cmidrule(lr){3-5}\cmidrule(lr){6-8}
Method & $T$ & O & G & X & O & G & X \\
\midrule
\gentable{cascadesim}
\bottomrule
\end{tabular}
\end{table}

\para{Cost per 1,000 decisions.}
Table~\ref{tab:costs} prices every decider on tier S at list prices: the
LLMs' tokens at the providers' prices, and the decision models' input
tokens at those of decision-model APIs (Appendix~\ref{app:sembench}), each checked in
November 2026 with its source recorded in the release. A packed request
is billed once, so each decision carries its share of the request's
tokens. The table also gives each decision model's GPU time on an A100,
the cost of serving it oneself. The pplx models'
GPU time is their servers' own timing of each request on an A100.
elephant-1 runs on vLLM, which reports no such timing, so its GPU time is
a decision's prompt tokens divided by its throughput on one A100 kept
busy. We measured this throughput for every model on SemBench's reviews
and complaints, raising the number of requests in flight until it stopped
growing: elephant-1 reads \ThruTokEOneLo--\ThruTokEOneHi{} input tokens per
second, pplx-flash \ThruTokFlashLo--\ThruTokFlashHi{} and pplx-decider
\ThruTokPplxLo--\ThruTokPplxHi. For the pplx models this basis exceeds
their servers' own timing by \CostBenchOverMin--\CostBenchOverMax, so if
anything it overstates elephant-1's cost. At \CostGpuHour{} per
GPU-hour on demand, pplx-decider's GPU time costs
\CostSelfPplxMin--\CostSelfPplxMax{} per 1,000 decisions, three to four
times its assumed list price. Served this way, it still costs less than
every LLM except Gemini 2.5 Flash with one-word answers, which costs
about as much on Movies.

\para{Tokens and time.}
The decision models read \CostDMTokMin--\CostDMTokMax{} input tokens per
decision and write none, and the LLMs write
\CostLLMOutMin--\CostLLMOutMax{} output tokens per decision. The LLMs read
\CostLLMInMin--\CostLLMInMax{} input tokens per decision, and the
few-shot prompts as many as \CostFewInMax. Packed, pplx-decider spends
about \CostDMMsPerDecision{} ms of server time per decision on one A100,
whereas the LLMs take a median of \CostLLMSecMin--\CostLLMSecMax{}
seconds per call through the gateway.

\begin{table}[h]
\caption{Cost of deciding on \bench tier S: dollars per 1,000 decisions at
central list prices, and A100 GPU-seconds per 1,000 decisions for the
decision models (packed requests).}
\label{tab:costs}
\small
\setlength{\tabcolsep}{2.6pt}
\begin{tabular}{@{}l rrr r@{}}
\toprule
& \multicolumn{3}{c}{\$ per 1,000} & GPU-s \\
\cmidrule(lr){2-4}
Decider & Movies & Veh. & Prod. & per 1,000 \\
\midrule
\gentable{costs}
\bottomrule
\end{tabular}
\end{table}

\para{Evidence at equal cost.}
Every configuration of the escalation runs costs its resolutions per query
times the price of one: an LLM call at its central price, or a label at
\CostLabelPrice, an assumed price that we vary from \CostLabelPriceLow{}
to \CostLabelPriceHigh. Per domain and dollar budget per query, we take
the configuration of each source with the lowest error against the gold
that fits, chosen on the same gold for both sources; the 200 labels per
atom are common to every configuration and not counted. The best LLM
evidence spends at most \CostBestLLMSpend{} per query.

\para{Where labels win.}
The smallest label budget beats the best LLM evidence in every domain at
every label price, so labels win from \CostCrossLow, \CostCrossCentral{}
or \CostCrossHigh{} of evidence per query as the label price rises. The
crossover is the same with the prices we used before checking them, and
without the hosted LLMs as escalation targets.

\begin{table*}[t]
\caption{\bench version~1.1 (five Vehicles atoms, tier S,
\BVInstancesEval{} instances): mean AUROC over the atoms and answer
error against the gold, with the rule chosen on the other instances (25
draws of 200 labels per atom) and the error's 95\% interval. 8 ex.:
eight labeled examples in the prompt; token: token probabilities. Best
per column in bold.}
\label{tab:v11}
\centering
\small
\begin{tabular}{@{}lccc@{}}
\toprule
Engine & AUROC & Error & 95\% interval \\
\midrule
\gentable{v11engines}
\bottomrule
\end{tabular}
\end{table*}
\begin{table*}[t]
\caption{Best decision model minus best LLM, answer error averaged over
templates (rule chosen on the other instances, 25 draws of 200 labels per
atom), on tier S, on the complaints received after every model's release
(slice), and the change, with 95\% intervals; negative favors the
decision model. Only LLMs run on both sets count. pplx: pplx-decider;
e1: elephant-1; Llama: Llama 3.1 405B, token.}
\label{tab:postcutoff}
\centering
\small
\begin{tabular}{@{}lccc@{}}
\toprule
Atoms, reference & Tier S & Slice & Change \\
\midrule
\gentable{postcutoff}
\bottomrule
\end{tabular}
\end{table*}

\section{DecideBench Version 1.1}
\label{app:v11}

Version~1.1 adds five Vehicles atoms that are not about sentiment:
whether the police were called and whether anyone needed medical
attention, from further form fields, and whether a complaint concerns
the brakes, the air bags or the steering, from NHTSA's component field.
Their positive rates range from \BVRateMin{} to \BVRateMax; deaths, with
\BVDeathPos{} positives at tier S, are left out. The component gold is
clean: on complaints that list one component, the decision models
recover it with an AUROC of at least \BVCompAucMin. The same templates
give \BVInstances{} new tier-S instances.

\para{Results.}
To check whether the findings of Section~\ref{sec:q2} carry over to
predicates that are not about sentiment, we ran every engine on the new
atoms and computed each engine's answer error against the gold as in
Table~\ref{tab:engines} (Table~\ref{tab:v11}). They do. pplx-decider has
the highest mean AUROC and the lowest error, and elephant-1 comes second.
pplx-decider's error minus that of Llama 3.1 405B with token
probabilities, the strongest LLM on the original atoms, is \BVGapLlama{}
(95\% interval \BVGapLlamaLo{} to \BVGapLlamaHi). The closest LLM is
Mistral Large 3 with eight labeled examples, at \BVGapBest, inside the
noise (\BVGapBestLo{} to \BVGapBestHi). Escalation repeats Section~\ref{sec:q3}: against the gold,
sending a cascade's uncertain decisions to an LLM raises its error by
\BVCascRawMin--\BVCascRawMax{} when the LLM's answers are taken as final
and by at most \BVCascCalMax{} when they are calibrated, while scored
against the LLM's own answers the same raw cascades look
\BVCascOwnMin--\BVCascOwnMax{} better.

\section{Complaints Received After the Models' Release}
\label{app:postcutoff}

The decision models were released on \PcDmRelease{} and do not list
their training data, so the complaints of tier S, received from 2020 to
2024, may have been part of it, as they may have been for every LLM. To
check whether the decision models' lead depends on that, we collected
the \PcComplaints{} complaints, about \PcVehicles{} vehicles, that NHTSA
received from \PcFrom{} to \PcTo, after every model we use was released.
We applied the filters and templates of tier S; asked every decision
model, gpt-oss-120b, Llama 4 Maverick and Mistral Large 3 (verbal),
Llama 3.1 405B (token) and, on the original atoms, the two hosted LLMs;
and
built a text reference with the same panel and reading rules as for
tier S.

On the slice, the lead does not change beyond noise
(Table~\ref{tab:postcutoff}). In every
comparison the gap between the best decision model and the best LLM
changes from tier S to the slice by less than its noise, and the
decision model is ahead on the slice; on the original atoms, under
either reference, the slice's own interval includes zero. Per decision,
the gap in mean AUROC between pplx-decider and Llama 3.1 405B changes by
\PcAucChange{} (\PcAucChangeLo{} to \PcAucChangeHi). Every engine's
error against the gold is \PcGoldRiseMin--\PcGoldRiseMax{} higher on the
slice, because the forms of recent complaints agree less with their
narratives: of the complaints whose form says the vehicle was towed, the
narrative says so for only \PcTowPrec. This is one more reason to score
each engine against both references.

\FloatBarrier

\fi

\end{document}